%% file: main.tex
\documentclass[sigplan,screen,nonacm]{acmart}

\usepackage{xspace}
\usepackage{booktabs}
\usepackage{tabularx}
\usepackage{array}
\usepackage{listings}
\usepackage{placeins}
\usepackage{pgf}

\setcopyright{none}
\copyrightyear{}
\acmDOI{}
\acmISBN{}

\title[Algebraic Properties of Integer Division]{Algebraic Properties of
Integer Division for Compilers}

\hypersetup{%
  pdftitle={Algebraic Properties of Integer Division for Compilers},
  pdfsubject={Algebraic properties of integer quotient and remainder for compiler reasoning},
  pdfkeywords={integer division, quotient, remainder, compiler reasoning, expression simplification, formal verification}%
}

\input{authors}
\input{macros}
\newcommand{\IncludeRelatedWorkAppendix}{}
\newcommand{\IncludeArtifactAppendix}{}
\begin{document}

\begin{abstract}
\input{sections/00-abstract}
\end{abstract}


\maketitle

\input{sections/01-introduction}
\input{sections/02-algebraic-properties}
\input{sections/03-mechanized-validation}
\input{sections/04-cross-compiler-validation}
\input{sections/05-catalogue-in-compiler}
\input{sections/06-related-work}

\input{appendices}

\balance
\bibliographystyle{ACM-Reference-Format}
\bibliography{references}

\end{document}

%% file: authors.tex
\author{Xiang Gao}
\affiliation{%
  \institution{NVIDIA}%
  \city{Santa Clara}%
  \state{California}%
  \country{USA}%
}
\email{xgao@nvidia.com}
\hypersetup{pdfauthor={Xiang Gao}}

%% file: macros.tex
\makeatletter
\newcommand{\PaperPublicInfo}[1]{\if@ACM@anonymous\else#1\fi}
\makeatother

\newcommand{\nvFuser}{\mbox{nvFuser}\xspace}
\newcommand{\nvFuserLink}{\mbox{\href{https://github.com/NVIDIA/Fuser}{nvFuser}}\xspace}
\newcommand{\exactdiv}{\mathbin{\div}}
\newcommand{\idiv}[1]{\mathbin{/_{\!#1}}}
\newcommand{\irem}[1]{\mathbin{\%_{\!#1}}}
\newcommand{\ediv}{\idiv{\mathrm E}}
\newcommand{\erem}{\irem{\mathrm E}}
\newcommand{\tdiv}{\idiv{\mathrm T}}
\newcommand{\trem}{\irem{\mathrm T}}
\newcommand{\fdiv}{\idiv{\mathrm F}}
\newcommand{\frem}{\irem{\mathrm F}}
\newcommand{\cdiv}{\idiv{\mathrm C}}
\newcommand{\crem}{\irem{\mathrm C}}
\newcommand{\SameSign}[2]{\operatorname{sameSign}(#1,#2)}
\newenvironment{profileconditions}{%
  \par\noindent
  \begingroup\footnotesize
  \renewcommand{\arraystretch}{1.05}%
  \begin{tabular}{@{}>{\raggedright\arraybackslash}p{0.22\columnwidth}>{\raggedright\arraybackslash}p{0.73\columnwidth}@{}}
  \toprule
  Profile(s) & Required condition \\
  \midrule
}{%
  \bottomrule
  \end{tabular}
  \endgroup
  \par
}
\newenvironment{profilestatements}{%
  \par\noindent
  \begingroup\footnotesize
  \renewcommand{\arraystretch}{1.05}%
  \begin{tabular}{@{}>{\raggedright\arraybackslash}p{0.22\columnwidth}>{\raggedright\arraybackslash}p{0.73\columnwidth}@{}}
  \toprule
  Profile(s) & Statement \\
  \midrule
}{%
  \bottomrule
  \end{tabular}
  \endgroup
  \par
}

%% file: sections/00-abstract.tex
Integer quotient and remainder are pervasive in compiler-generated code. For
example, \nvFuserLink, a GPU tensor compiler, uses them to recover tensor
coordinates from linearized GPU indices and construct predicates guarding
memory accesses. Simplifying them can reduce address arithmetic and remove
division from bounds checks, but depends on laws that vary with the division
convention.

We unify and extend the algebra of integer quotient and remainder across
Euclidean, truncating, floor, and ceiling division. Using unrounded rational
division as a common reference, we develop a catalogue of fourteen law
families across these conventions, identifying preserved identities, conditional laws, replacement
formulas, and properties arising from discreteness. Remainder constraints
link quotient and remainder laws and explain how conditions in different
law families are related. The catalogue also identifies equivalent results
expressed in different forms and distinguishes exact characterizations from
simpler sufficient tests.
New truncating results characterize remainder equality for congruent inputs
and quotient additivity exactly. For addition with an exactly divisible
addend and remainder reduction of sums, we strengthen prior sufficient sign
conditions to necessary and sufficient conditions.

We formalize and prove the algebraic laws in a publicly available Lean
package. An audit of LLVM, MLIR,
TVM, GCC, HotSpot, and Binaryen produces 30 proposed changes: 8 correctness
repairs and 22 optimizations. The repairs expose omitted premises in rules,
analyses, and lowering code; the optimizations use the theorem conditions to
relax guards and enable additional rewrites.

The algebra also underpins \nvFuser's scalar simplifier: selected truncating
laws become rewrites and their conditions become fact checks. A complete
simplification trace shows how these rewrites compose. An ablation study
examines their effects on index hoisting, generated code, GPU performance,
and compilation time.

%% file: sections/01-introduction.tex
\section{Introduction}
\label{sec:introduction}

Integer quotient and remainder occur throughout the indices, bounds,
predicates, and layouts of \nvFuserLink, a GPU tensor compiler. Consider a
simplifier that encounters a truncating integer quotient
\[
  (8i+7)\tdiv 8.
\]
Replacing it by $i$ is sound when $i\geq0$.  It is already false at $i=-1$:
the left side is $0$, while the proposed result is $-1$.  The aligned term
cancels exactly, but whether the leftover $7$ changes the rounded quotient
depends on a sign fact.  Such conditional laws occur throughout compiler
indices, layouts, bounds, and predicates, where quotient and remainder
simplification can expose cancellation, simplify address arithmetic, or remove
division from a condition.

Prior work compares signed-division conventions and their algebraic properties
\cite{boute1992,bantchev2006_divmod}, derives compiler transformations for
positive affine expressions \cite{amarasinghe1999}, and mechanizes many signed
laws for Euclidean, floor, and truncating division~\cite{coq8132_intdiv}.
What remains fragmented is the algebra across these settings. For each
familiar transformation, an engineer needs to understand what survives
rounding, which conditions restore an identity, and what replaces it when
its familiar form fails. These questions connect whole law families across
division conventions.
Mainstream compilers nevertheless encode such answers rule by rule. Some guards
are stronger than the mathematics requires and others are weaker than
correctness requires. Compiler code can therefore miss valid transformations
and apply invalid ones. We found both kinds of mismatch across the sample.

We give a systematic account of fourteen families of quotient and
remainder laws over the integers, covering Euclidean, truncating, floor,
and ceiling division.
Unrounded rational division supplies a common reference for what survives
rounding, what conditions restore an identity, what formulas replace it,
and what properties arise from discreteness alone.
The reconstruction identity $a=dq+r$ connects these laws by showing how
the range and sign of the remainder control which quotient identities
hold. We distinguish exact conditions from simpler sufficient tests
based on sign, range, divisibility, and common factors. Within this
framework, we give new exact characterizations for truncating division,
including when congruent dividends have equal remainders and when the
quotient of a sum equals the sum of the quotients.

The addition laws illustrate how the catalogue extends familiar
identities and shows where their conditions come from. When $a$ is
divisible by $d$, Coq's rule allows $(a+b)\tdiv d$ to split into
$(a\tdiv d)+(b\tdiv d)$ if $a+b$ and $b$ have the same sign or either
is zero~\cite{coq8132_intdiv}.
Theorem~\ref{thm:addition-exact-addend} adds the case where $b$ is
divisible by $d$ and shows that these cases exhaust the valid splits.
TVM's arithmetic rewrite simplifier~\cite{ChenEtAl2018TVM} leaves
$(8x-16)\tdiv8$ and $(8x-16)\trem8$ unchanged for an unconstrained
signed $x$. At $x=3$, Coq's sign condition fails because the full
dividend $8x-16=8$ is positive and the remaining addend $-16$ is
negative. Both addends are multiples of eight for every $x$, so the
divisibility condition holds. Our patch
checks the constant residual for divisibility by eight and rewrites
the quotient to $x-2$ and the remainder to zero.

The quotient split is one application of a more general result about
remainders. Theorem~\ref{thm:congruence-remainders} classifies what
happens to a remainder when the dividend changes by a multiple of $d$.
Boute observed
that this can change the truncating remainder~\cite[Sec.~3.1]{boute1992}.
We prove that two congruent dividends have the same truncating remainder
exactly when their signs are compatible or both are divisible by $d$.
Otherwise the remainder of the positive dividend exceeds that
of the negative dividend by exactly $|d|$. For Euclidean, floor, and
ceiling division, congruence alone suffices. This one characterization
gives the exact conditions for two different addition laws. In
Theorem~\ref{thm:addition-exact-addend}, $a+b$ and $b$ are congruent
because $d$ divides $a$, and by quotient--remainder reconstruction
their remainders agree exactly when the quotient splits. In
Theorem~\ref{thm:remainder-sum}, $a+b$ is congruent to the sum of its
addends' remainders. The same test admits mixed-sign addends when the
original and reduced sums have compatible signs. This criterion applies
to any congruent replacement of the dividend, including one found by
automated synthesis.

The full catalogue traces the effects of rounding across all fourteen
law families. Appendix~A of the supplementary material compares them
with prior algebraic results and formal libraries and explains how the
catalogue relates to automated methods for compiler transformations.

We prove and apply these results in three ways:
\begin{itemize}
  \item \textbf{Mechanized proof.} We formalize and prove all fourteen law
  families in a publicly available Lean package\PaperPublicInfo{ at
  \url{https://github.com/zasdfgbnm/int-div}}.

  \item \textbf{Retrospective cross-compiler audit.}  A targeted,
  non-exhaustive audit of division-related code in LLVM, MLIR, TVM, GCC,
  HotSpot, and Binaryen produced 30 proposed compiler changes: 8 correctness
  repairs and 22 optimizations.

  \item \textbf{Catalogue-driven compiler design.} The catalogue is the
  mathematical design basis of \nvFuser's scalar expression simplifier. Its
  integer-division note records an earlier public version of this research
  \cite{nvfuser_integer_division_note2024}. We explain how selected truncating
  laws become rewrite passes and their conditions become fact checks, then
  trace how several passes simplify one expression and measure their effects
  on generated code, GPU performance, and compilation time.
\end{itemize}

Section~\ref{sec:semantics} defines the four quotient--remainder profiles and
studies exactness and congruence, distributivity over addition, multiplicative
laws, reassociation of nested divisions, and cross-multiplication in order
comparisons.
Section~\ref{sec:validation} presents the Lean formalization,
Section~\ref{sec:cross-compiler} compares the results against compiler rules,
Section~\ref{sec:integration} traces the catalogue-driven design of a compiler
simplifier,
and Section~\ref{sec:related} places this algebra in the development from
division conventions to compiler-oriented algebra.

%% file: sections/02-algebraic-properties.tex
\section{Algebraic Properties of Integer Quotient and Remainder}
\label{sec:semantics}
\label{sec:property-algebra}


Exact division supports familiar identities: distributing over addition,
moving signs and factors, reassociating nested divisions, and
cross-multiplying inequalities.  Rounding may preserve such a law, restrict it
to a profile or a side condition, or replace it by a quotient--remainder law.
We organize the results by these familiar operations.  Where useful, we
distinguish exact characterizations from simpler sufficient conditions stated
using sign, range, congruence, divisibility, or
known-remainder facts.

\subsection{Rounding Semantics, Exactness, and Congruence}
\label{sec:profiles-representatives}

Exact division over the rationals is lossless: throughout, $a\exactdiv d$
denotes unrounded division in $\mathbb Q$, while integer quotient and remainder
operators always carry a profile subscript.  Thus multiplication by a nonzero
$d$ recovers $a$.  Integer division instead decomposes an input into a rounded
quotient and a remainder.  The quotient alone need not retain the input; the
remainder records what rounding discarded.

\paragraph{Four rounding semantics.}
For integers $x$ and $d\ne0$, a division profile selects $q,r\in\mathbb Z$ such
that
\[
  x=dq+r, \qquad |r|<|d|.
\]
Once a quotient is chosen, the remainder is fixed as $r=x-dq$; once a
remainder is chosen, divisibility by $d$ fixes $q=(x-r)\exactdiv d\in\mathbb Z$.
Signed-division
profiles differ in which quotient they select---or, equivalently, in the range
and sign of the corresponding remainder.

Four profiles recur across language standards, mathematical treatments, and
compiler IRs.  Boute calls a definition \emph{div-dominant} when it chooses
the quotient first and \emph{mod-dominant} when it chooses the remainder
first~\cite{boute1992}.  We treat this distinction as presentational rather
than semantic: Euclidean, truncating, floor, and ceiling division each admit
equivalent presentations of both kinds.  Table~\ref{tab:division-definitions}
shows them side by side.  We write $x\idiv{\rho}d$ and $x\irem{\rho}d$ for the
quotient and remainder selected by profile $\rho$.  We abbreviate the E/T/F/C
operations as $\ediv,\erem$; $\tdiv,\trem$; $\fdiv,\frem$; and
$\cdiv,\crem$.  The predicate $\SameSign{u}{v}$ means $uv\geq0$, so zero is
compatible with either sign; $\operatorname{trunc}$ rounds toward zero, and
$\operatorname{sgn}(z)\in\{-1,0,1\}$ denotes the sign of $z$.

\begin{table}[t]
  \caption{Equivalent quotient-first and remainder-first presentations of four
  signed quotient--remainder profiles over mathematical integers.  Under
  $d\ne0$, reconstruction $x=dq+r$, and the common bound $|r|<|d|$, the final
  column gives the profile-specific orientation of $r$; rows are grouped when
  profiles agree.}
  \label{tab:division-definitions}
  \footnotesize
  \renewcommand{\arraystretch}{1.15}
  \begin{tabular}{@{}
      >{\raggedright\arraybackslash}m{0.29\columnwidth}
      @{\hspace{3pt}}
      >{\centering\arraybackslash}m{0.37\columnwidth}
      @{\hspace{3pt}}
      >{\centering\arraybackslash}m{0.30\columnwidth}
      @{}}
    \toprule
    Profile
      & \shortstack{Quotient\\characterization}
      & \shortstack{Remainder\\orientation} \\
    \midrule
    \mbox{Euclidean (E)}
      & \shortstack{$q=\lfloor x\exactdiv d\rfloor$ if $d>0$;\\
          $q=\lceil x\exactdiv d\rceil$ if $d<0$}
      & $0\leq r$ \\
    \mbox{Truncating (T)}
      & $q=\operatorname{trunc}(x\exactdiv d)$
      & $\SameSign{r}{x}$ \\
    \mbox{Floor (F)}
      & $q=\lfloor x\exactdiv d\rfloor$
      & $\SameSign{r}{d}$ \\
    \mbox{Ceiling (C)}
      & $q=\lceil x\exactdiv d\rceil$
      & $\SameSign{r}{-d}$ \\
    \bottomrule
  \end{tabular}
\end{table}

The two presentations in each row define the same quotient and remainder.
Under reconstruction, the displayed condition selects exactly one admissible
remainder for the given $x$: a fixed one-sided interval of width $|d|$ for
E/F/C, and the side selected by the sign of a nonzero $x$ for T.  When $x=0$,
the T orientation is vacuous, but reconstruction and the strict bound force
$q=r=0$.  Thus choosing either the quotient or the remainder determines the
other.

The opening example now has an immediate profile test.  For divisor $8$, the
candidate quotient $q=i$ for $x=8i+7$ leaves $r=7$, so reconstruction is
automatic: $x=8q+r$.
Under truncation, however, a nonzero remainder must have the dividend's sign.
The remainder is valid for $i\geq0$ and invalid for every $i\leq-1$; the case
$i=-1$ is the first failure and explains the opening counterexample.

\paragraph{When the quotient is zero.}
The condition under which integer division produces a zero quotient already
differs across the four profiles.

\begin{theorem}[Zero-quotient characterization]
\label{thm:zero-quotient}
Let $a,d\in\mathbb Z$ with $d\ne0$, and let
$\rho\in\{\mathrm E,\mathrm T,\mathrm F,\mathrm C\}$.  The statements
$a\idiv{\rho}d=0$ and $a\irem{\rho}d=a$ are equivalent, and each is
equivalent to the condition in the row for $\rho$:
\begin{profileconditions}
  E & $0\leq a<|d|$ \\
  T & $|a|<|d|$ \\
  F & $|a|<|d|$ and $\SameSign{a}{d}$ \\
  C & $|a|<|d|$ and $\SameSign{a}{-d}$ \\
\end{profileconditions}
\end{theorem}
The magnitude test $|a|<|d|$ alone characterizes a zero quotient only for
truncation.  For E/F/C, the dividend must also lie on the profile-selected side
of zero; a compiler therefore needs the division profile, not just a magnitude
bound, to simplify the quotient to zero and the remainder to the dividend.

\paragraph{Divisibility and congruence.}
The next results use divisibility both to identify exact division and to
compare remainder representatives.

\begin{definition}[Divisibility and congruence]
\label{def:divisibility-congruence}
For $x,d\in\mathbb Z$, we write $d\mid x$, read ``$d$ divides $x$,'' when
there exists $k\in\mathbb Z$ such that $x=kd$.  For $a,b,d\in\mathbb Z$, we
write $a\equiv b\pmod d$, read ``$a$ is congruent to $b$ modulo $d$,'' when
\[
  d\mid(a-b).
\]
\end{definition}

\paragraph{Exactness.}
Divisibility is the profile-independent case in which the remainder vanishes:

\begin{theorem}[Exact divisibility]
\label{thm:exact-divisibility}
For every $a,d\in\mathbb Z$ with $d\ne0$ and every
$\rho\in\{\mathrm E,\mathrm T,\mathrm F,\mathrm C\}$,
\[
  d\mid a\quad\Longleftrightarrow\quad a\irem{\rho}d=0.
\]
\end{theorem}

\paragraph{Congruence and remainders.}
Congruence compares inputs whose difference is a multiple of $d$.  For
example, $17\equiv5\pmod4$ because $17-5=3\cdot4$.

\begin{theorem}[Congruence and remainder representatives]
\label{thm:congruence-remainders}
Let $a,b,d\in\mathbb Z$ with $d\ne0$.  Every profile satisfies
\[
  a\equiv a\irem{\rho}d\pmod d,
  \qquad \rho\in\{\mathrm E,\mathrm T,\mathrm F,\mathrm C\}.
\]
For E/F/C, equality of remainders is characterized by
\[
  a\irem{\rho}d=b\irem{\rho}d
  \quad\Longleftrightarrow\quad
  a\equiv b\pmod d,
  \qquad \rho\in\{\mathrm E,\mathrm F,\mathrm C\}.
\]
For T, equality of remainders is characterized by
\[
  \begin{aligned}
    a\trem d=b\trem d
    &\quad\Longleftrightarrow\quad
    a\equiv b\pmod d\\
    &\qquad{}\land
    \bigl(\SameSign{a}{b}\ \lor\ d\mid a\ \lor\ d\mid b\bigr).
  \end{aligned}
\]
If the congruent truncating inputs are nonmultiples on opposite sides of zero,
their representatives instead differ by one divisor magnitude:
\[
\begin{gathered}
  a\equiv b\pmod d,\qquad d\nmid a,\qquad d\nmid b,\\[-2pt]
  \begin{aligned}
    a>0>b &\quad\Longrightarrow\quad a\trem d=(b\trem d)+|d|,\\
    a<0<b &\quad\Longrightarrow\quad a\trem d=(b\trem d)-|d|.
  \end{aligned}
\end{gathered}
\]
\end{theorem}
Thus truncation uses one representative on each side of zero; crossing zero
switches to the adjacent representative.
For example, $1\equiv-1\pmod2$, but their truncating remainders are $1$ and
$-1$; they differ by $|2|$.

\subsection{Distributivity over Addition}

\paragraph{Why quotient addition can fail.}
Rational division is additive:
\[
  (a+b)\exactdiv d=(a\exactdiv d)+(b\exactdiv d).
\]
The reconstructed addends satisfy
\begin{equation}
  a+b
  =d\bigl((a\idiv{\rho}d)+(b\idiv{\rho}d)\bigr)
   +\bigl((a\irem{\rho}d)+(b\irem{\rho}d)\bigr).
  \label{eq:additive-reconstruction}
\end{equation}
The candidate quotient is therefore the sum of the two quotients, and the
candidate remainder is the sum of the two remainders.  Quotient additivity
fails exactly when that remainder sum must be normalized back into the
profile's remainder range.  Even positive constants can produce such a carry:

\begin{equation}
\begin{aligned}
 (1+1)\idiv{\rho}2&=1\ne0=(1\idiv{\rho}2)+(1\idiv{\rho}2),
   &&\rho\in\{\mathrm E,\mathrm T,\mathrm F\},\\
 (1+1)\cdiv2&=1\ne2=(1\cdiv2)+(1\cdiv2).
\end{aligned}
\label{eq:quotient-addition-counterexample}
\end{equation}

\paragraph{Exact condition for quotient addition.}

\begin{theorem}[Addition without carry]
\label{thm:addition-no-carry}
Let $a,b,d\in\mathbb Z$ with $d\ne0$.  For a profile
$\rho\in\{\mathrm E,\mathrm T,\mathrm F,\mathrm C\}$, define
\[
  u=(a\irem{\rho}d)+(b\irem{\rho}d).
\]
Then
\[
  (a+b)\idiv{\rho}d
  =(a\idiv{\rho}d)+(b\idiv{\rho}d)
\]
if and only if the common magnitude condition
\[
  |u|<|d|
\]
holds, together with the following additional condition when
$\rho=\mathrm T$:
\[
  \SameSign{u}{a+b}
\]
\end{theorem}
For E/F/C, no further condition is needed: the two remainder summands already
lie on the profile-selected side of zero, so their sum has the required
orientation.  Truncation must additionally compare the sign of $u$ with that
of $a+b$.  The exact test still mentions realized remainders; two common
hypotheses give direct tests on the addends.

\paragraph{Exactly divisible addend.}
\begin{theorem}[Addition with an exactly divisible addend]
\label{thm:addition-exact-addend}
Let $a,b,d\in\mathbb Z$ with $d\ne0$ and $d\mid a$.  For
$\rho\in\{\mathrm E,\mathrm F,\mathrm C\}$,
\begin{align*}
  (a+b)\idiv{\rho}d
    &=(a\idiv{\rho}d)+(b\idiv{\rho}d),\\
  (a+b)\irem{\rho}d&=b\irem{\rho}d.
\end{align*}
For $\rho=\mathrm T$, the following statements are equivalent:
\begin{enumerate}
  \item $(a+b)\tdiv d=(a\tdiv d)+(b\tdiv d)$;
  \item $(a+b)\trem d=b\trem d$;
  \item $\SameSign{a+b}{b}\ \lor\ d\mid b$.
\end{enumerate}
In particular, $\SameSign{a}{b}$ is sufficient for these equivalent
statements.
\end{theorem}

\paragraph{Shared factor and bounded addend.}
\begin{theorem}[Addition in a shared-factor window]
\label{thm:addition-shared-factor}
Let $a,b,d,g\in\mathbb Z$ with $d\ne0$, $g\mid a$, and $g\mid d$.  These
assumptions imply $g\ne0$.  Let
$\rho\in\{\mathrm E,\mathrm T,\mathrm F,\mathrm C\}$.  The following table
gives sufficient conditions for the two identities below:
\begin{profileconditions}
  E & $0\leq b<|g|$ \\
  T & $|b|<|g|$ and $\SameSign{a}{b}$ \\
  F & $|b|<|g|$ and $\SameSign{b}{d}$ \\
  C & $|b|<|g|$ and $\SameSign{b}{-d}$ \\
\end{profileconditions}
\begin{align*}
  (a+b)\irem{\rho}d&=(a\irem{\rho}d)+b,\\
  (a+b)\idiv{\rho}d&=a\idiv{\rho}d.
\end{align*}
\end{theorem}
Choosing $g=\gcd(a,d)$ gives the widest window provided by this criterion.

\paragraph{Remainder of a sum.}
For E/F/C, reducing the sum of the remainders still gives the remainder even
when quotient additivity fails.  Truncation additionally needs the sign
condition stated below.

\begin{theorem}[Remainder of a sum]
\label{thm:remainder-sum}
Let $a,b,d\in\mathbb Z$ with $d\ne0$.  For
$\rho\in\{\mathrm E,\mathrm F,\mathrm C\}$,
\[
  (a+b)\irem{\rho}d=
  \bigl((a\irem{\rho}d)+(b\irem{\rho}d)\bigr)\irem{\rho}d.
\]
For truncation, define $s=(a\trem d)+(b\trem d)$.  Then
\[
  (a+b)\trem d=s\trem d
\]
if and only if
\[
  \SameSign{a+b}{s}\ \lor\ d\mid(a+b).
\]
In particular, $\SameSign{a}{b}$ is sufficient for the truncating identity.
\end{theorem}
The truncating condition cannot be dropped:
$(a,b,d)=(4,-2,3)$ makes the two sides $2$ and $-1$.

\subsection{Multiplicative Laws}

For $a,b,c,d,g,k\in\mathbb Z$ with $c,d,g\ne0$, exact division satisfies the
following sign, scaling, and cancellation laws:
\[
\begin{aligned}
  a\exactdiv(-d)&=-(a\exactdiv d)=(-a)\exactdiv d,\\
  k(b\exactdiv c)&=(kb)\exactdiv c,\\
  (ga)\exactdiv(gd)&=a\exactdiv d.
\end{aligned}
\]
For integer division, operand negation is profile-sensitive, quotient scaling
holds uniformly across profiles when the inner division is exact, and
remainder admits profile-uniform multiplication and common-factor laws.

\paragraph{Negating operands.}
Negating the divisor preserves the reconstruction as
\[
  a=dQ+R=(-d)(-Q)+R,
\]
whereas negating the dividend gives
\[
  -a=d(-Q)+(-R).
\]
These pairs need correction precisely when the resulting remainder has the
wrong canonical orientation for the selected profile.

\begin{theorem}[Negating operands]
\label{thm:negating-operands}
Let $a,d\in\mathbb Z$ with $d\ne0$, let
$\rho\in\{\mathrm E,\mathrm T,\mathrm F,\mathrm C\}$, and define
$Q=a\idiv{\rho}d$ and $R=a\irem{\rho}d$.  Then:
\smallskip
\noindent\emph{1. Negating the divisor.}
The pair $(a\idiv{\rho}(-d),a\irem{\rho}(-d))$ is
\begin{profilestatements}
  E/T
    & $(-Q,R)$ \\
  F
    & $\begin{cases}
        (-Q,0),&d\mid a,\\
        (-Q-1,R-d),&d\nmid a
      \end{cases}$ \\
  C
    & $\begin{cases}
        (-Q,0),&d\mid a,\\
        (-Q+1,R+d),&d\nmid a
      \end{cases}$ \\
\end{profilestatements}
\smallskip
\noindent\emph{2. Negating the dividend.}
The pair $((-a)\idiv{\rho}d,(-a)\irem{\rho}d)$ is
\begin{profilestatements}
  E
    & $\begin{cases}
        (-Q,0),&d\mid a,\\
        (-Q-\operatorname{sgn}(d),|d|-R),&d\nmid a
      \end{cases}$ \\
  T
    & $(-Q,-R)$ \\
  F
    & $\begin{cases}
        (-Q,0),&d\mid a,\\
        (-Q-1,d-R),&d\nmid a
      \end{cases}$ \\
  C
    & $\begin{cases}
        (-Q,0),&d\mid a,\\
        (-Q+1,-d-R),&d\nmid a.
      \end{cases}$ \\
\end{profilestatements}
\smallskip
\noindent\emph{3. Negating both operands.}
The pair $((-a)\idiv{\rho}(-d),(-a)\irem{\rho}(-d))$ is
\begin{profilestatements}
  E
    & $\begin{cases}
        (Q,0),&d\mid a,\\
        (Q+\operatorname{sgn}(d),|d|-R),&d\nmid a
      \end{cases}$ \\
  T/F/C
    & $(Q,-R)$ \\
\end{profilestatements}
\end{theorem}
\begin{samepage}
For truncation, all three operand-sign changes have the particularly simple
form
\[
  \begin{aligned}
    (-a)\tdiv d&=-(a\tdiv d),&
    (-a)\trem d&=-(a\trem d),\\
    a\tdiv(-d)&=-(a\tdiv d),&
    a\trem(-d)&=a\trem d,\\
    (-a)\tdiv(-d)&=a\tdiv d,&
    (-a)\trem(-d)&=-(a\trem d).
  \end{aligned}
\]
\end{samepage}
\paragraph{Scaling an exact quotient.}
For integer quotient, the scaling identity holds when the inner remainder is
zero:

\begin{theorem}[Homogeneity under exact division]
\label{thm:homogeneity-exact}
Let $k,b,c\in\mathbb Z$ with $c\ne0$ and $c\mid b$.  Every profile
$\rho\in\{\mathrm E,\mathrm T,\mathrm F,\mathrm C\}$ satisfies
\[
  k(b\idiv{\rho}c)=(kb)\idiv{\rho}c.
\]
\end{theorem}

\paragraph{Multiplicativity modulo $d$.}
Even when no corresponding quotient law is available, multiplication
preserves the product of the two remainders modulo $d$:
\[
\begin{aligned}
ab
  &=\bigl(d(a\idiv{\rho}d)+(a\irem{\rho}d)\bigr)
    \bigl(d(b\idiv{\rho}d)+(b\irem{\rho}d)\bigr)\\
  &\equiv(a\irem{\rho}d)(b\irem{\rho}d)\pmod d.
\end{aligned}
\]
Canonicalizing the product yields the following profile-uniform identity.

\begin{theorem}[Remainder of a product]
\label{thm:remainder-product}
Let $a,b,d\in\mathbb Z$ with $d\ne0$.  Every profile
$\rho\in\{\mathrm E,\mathrm T,\mathrm F,\mathrm C\}$ satisfies
\[
  ab\irem{\rho}d=
  \bigl((a\irem{\rho}d)(b\irem{\rho}d)\bigr)\irem{\rho}d.
\]
\end{theorem}
For T, the product of the operand remainders is zero or has the sign of $ab$;
unlike addition, no extra truncating sign condition is needed.

\paragraph{Common-factor cancellation for remainder.}
For integer remainder, a common factor of the dividend and divisor becomes the
scale of the reduced remainder.

\begin{theorem}[Common-factor cancellation for remainder]
\label{thm:common-factor-cancellation}
Let $a,b,g\in\mathbb Z$ with $b\ne0$, $g\mid a$, and $g\mid b$.  These
assumptions imply $g\ne0$.  Let $\operatorname{sgn}(g)\in\{-1,1\}$ be its
sign.  In the T/F/C row, $\rho$ denotes the indicated profile.  Then
\begin{profilestatements}
  E
    & $a\erem b=|g|\,\Bigl(
      \bigl(\operatorname{sgn}(g)(a\ediv g)\bigr)
      \erem\bigl(\operatorname{sgn}(g)(b\ediv g)\bigr)\Bigr)$ \\
  T/F/C
    & $a\irem{\rho}b=
      g\bigl((a\idiv{\rho}g)\irem{\rho}(b\idiv{\rho}g)\bigr)$ \\
\end{profilestatements}
\end{theorem}
Euclidean division keeps the outer scale positive; the other profiles retain
the signed factor and let their remainder orientation absorb it.

\subsection{Reassociation of Nested Divisions}

\paragraph{Successive division.}
Rational division freely reassociates
\[
  (a\exactdiv b)\exactdiv c=a\exactdiv(bc).
\]
Integer division also permits the two divisions to be combined, but the sign
normalization depends on the profile.
The formulas below make the first Euclidean divisor positive, while for F/C
they orient the first divisor by $\operatorname{sgn}(c)$ and make the second
divisor positive.

\begin{theorem}[Successive division]
\label{thm:successive-division}
Let $a,b,c\in\mathbb Z$ with $b\ne0$ and $c\ne0$.  Euclidean division
satisfies
\[
\begin{aligned}
  a\ediv(bc)
    &=\operatorname{sgn}(b)\bigl((a\ediv|b|)\ediv c\bigr),\\
  a\erem(bc)
    &=a\erem|b|+|b|\bigl((a\ediv|b|)\erem c\bigr).
\end{aligned}
\]
Truncating division satisfies
\[
\begin{aligned}
  a\tdiv(bc)&=(a\tdiv b)\tdiv c,\\
  a\trem(bc)&=a\trem b+b\bigl((a\tdiv b)\trem c\bigr).
\end{aligned}
\]
For each $\rho\in\{\mathrm F,\mathrm C\}$,
\[
\begin{aligned}
  a\idiv{\rho}(bc)
    &=\bigl(a\idiv{\rho}(\operatorname{sgn}(c)b)\bigr)
      \idiv{\rho}|c|,\\
  a\irem{\rho}(bc)
    &=a\irem{\rho}(\operatorname{sgn}(c)b)\\
    &\quad+\operatorname{sgn}(c)b
      \Bigl(
        \bigl(a\idiv{\rho}(\operatorname{sgn}(c)b)\bigr)
        \irem{\rho}|c|
      \Bigr).
\end{aligned}
\]
\end{theorem}
The truncating formulas need no sign normalization.  Euclidean division makes
the first divisor positive and corrects the final quotient by
$\operatorname{sgn}(b)$.  Floor and ceiling orient the first divisor by
$\operatorname{sgn}(c)$ and make the second divisor positive.  For example,
with floor semantics and $(a,b,c)=(-17,5,-3)$, first divide by $-5$ to obtain
$(3,-2)$, then divide $3$ by $3$ to obtain $(1,0)$.  The formulas give the
final pair $(1,-2)$ for division by $-15$.

\paragraph{Division by a quotient.}
Rational algebra also permits $a\exactdiv(b\exactdiv c)=(ac)\exactdiv b$.
Rather than characterize every valid rounded instance, we use the
profile-independent sufficient condition $c\mid b$, which makes the inner
quotient exact;
the resulting identities are as follows.

\begin{theorem}[Division by an exact quotient]
\label{thm:division-exact-quotient}
Let $a,b,c\in\mathbb Z$ with $b\ne0$, $c\ne0$, and $c\mid b$.  In the T/F/C
row, $\rho$ denotes the indicated profile.  Then
\begin{profilestatements}
  E
    & $a\ediv(b\ediv c)=
      (a\cdot|c|)\ediv(\operatorname{sgn}(c)b)$ \\
  T/F/C
    & $a\idiv{\rho}(b\idiv{\rho}c)=(ac)\idiv{\rho}b$ \\
\end{profilestatements}
\end{theorem}
The Euclidean row keeps the effective divisor orientation unchanged when the
exact inner quotient is formed; the other three profiles can use the direct
rational form.

\subsection{Order and Cross-Multiplication}

For an integer threshold $D$, even rational division requires a sign case when
an inequality is multiplied by its divisor:
\[
  i\exactdiv d<D
  \quad\Longleftrightarrow\quad
  \begin{cases}
    i<Dd,&d>0,\\
    Dd<i,&d<0.
  \end{cases}
\]
Integer quotient retains that sign split and shifts the boundary according to
the rounding profile.

\begin{theorem}[Eliminating a quotient from a strict inequality]
\label{thm:quotient-order}
Let $i,d,D\in\mathbb Z$ with $d\ne0$.  Then the following equivalences hold.
\begin{profilestatements}
  E
    & $(i\ediv d<D)\Longleftrightarrow
      \begin{cases}
        i<Dd,&d>0,\\
        (D-1)d\leq i,&d<0
      \end{cases}$ \\
  T
    & $(i\tdiv d<D)\Longleftrightarrow
      \begin{cases}
        i<Dd,&i\geq0,\ d>0,\\
        (D-1)d\leq i,&i\geq0,\ d<0,\\
        i\leq(D-1)d,&i<0,\ d>0,\\
        Dd<i,&i<0,\ d<0
      \end{cases}$ \\
  F
    & $(i\fdiv d<D)\Longleftrightarrow
      \begin{cases}
        i<Dd,&d>0,\\
        Dd<i,&d<0
      \end{cases}$ \\
  C
    & $(i\cdiv d<D)\Longleftrightarrow
      \begin{cases}
        i\leq(D-1)d,&d>0,\\
        (D-1)d\leq i,&d<0
      \end{cases}$ \\
\end{profilestatements}
\end{theorem}

%% file: sections/03-mechanized-validation.tex
\section{Mechanized Validation}
\label{sec:validation}

Every mathematical claim in Section~2---including Table~1,
Definition~\ref{def:divisibility-congruence}, all 14 numbered theorems, and the
worked examples---is formalized and proved in Lean. The formal statements use
the same hypotheses, conclusions, and profile-specific cases as the paper. The
\texttt{Specification.lean} module proves the equivalence of Table~1's
quotient-rounding and remainder-oriented specifications and exposes their common
reconstruction, bound, orientation, and uniqueness properties.
\texttt{Paper.lean} uses this interface to state the numbered results in
publication order, with a profile parameter selecting their cases.

The standalone proof package pins the toolchain and dependencies used to check
the proofs. Running \texttt{lake build} and \texttt{lake lint} in the package root
checks the package; an external Lean
development can import the paper-facing declarations with
\texttt{import IntegerDivision}. The package README gives the module map and
build instructions. The accompanying publication artifact, distributed as
ancillary material with the preprint, also contains a copy in \texttt{lean/}.

%% file: sections/04-cross-compiler-validation.tex
\section{Cross-Compiler Validation}
\label{sec:cross-compiler}

We use the catalogue in Section~\ref{sec:semantics} retrospectively as an audit
specification, comparing division-related compiler rules with the theorem
conditions. We ask whether facts already available to each rule can make it
safer or more effective. We
performed a targeted, non-exhaustive audit of division and remainder rewrites,
analyses, and lowerings in six systems:
LLVM \cite{LattnerAdve2004LLVM}, MLIR \cite{LattnerEtAl2021MLIR}, TVM
\cite{ChenEtAl2018TVM}, GCC \cite{Novillo2005Propagation}, HotSpot
\cite{PalecznyEtAl2001HotSpot}, and Binaryen \cite{BinaryenProject}. The cases
below are concrete findings, not estimates of prevalence among systems.

The same mismatch appeared in both directions. A compiler often already has
most of the information a law needs---a sign, range, divisibility fact, or bit
width---but the rule's guard does not match the theorem. A weak
guard admits an invalid rewrite; a strong guard misses a valid one. The
catalogue turns a general safety question into a checkable comparison between
an implementation guard and a stated condition.

The audit produced 30 proposed compiler changes: 8 correctness repairs and 22
optimizations, broken down by system in Table~\ref{tab:compiler-outcomes}. The
accompanying publication artifact, distributed as ancillary material with the
preprint, documents all 30 changes in \texttt{compiler-changes/}, with
implementation patches, regression tests, and recorded before/after validation
at pinned upstream revisions. All
eight repairs have standalone reproducers. Repairs include incorrect analysis
facts and interface semantics, so the count does not mean eight observed
executable miscompilations. None of the changes has been submitted upstream at
the time of this version.

\begin{table}[b]
  \caption{Proposed compiler changes from the non-exhaustive audit.}
  \label{tab:compiler-outcomes}
  \centering
  \footnotesize
  \renewcommand{\arraystretch}{1.15}
  \setlength{\tabcolsep}{9pt}
  \begin{tabular}{@{}lrrr@{}}
    \toprule
    System & Optimization & Repair & Total \\
    \midrule
    LLVM     & 1 & 2 & 3 \\
    MLIR     & 10 & 4 & 14 \\
    TVM      & 2 & 1 & 3 \\
    GCC      & 3 & 0 & 3 \\
    HotSpot  & 4 & 0 & 4 \\
    Binaryen & 2 & 1 & 3 \\
    \midrule
    Total    & 22 & 8 & 30 \\
    \bottomrule
  \end{tabular}
\end{table}

\paragraph{Scope.}
We report only local changes that reuse facts or mechanisms already present in
the compiler and require no new pass, solver, or data-flow framework. Thus each
change improves correctness or optimization coverage without adding analysis
infrastructure. The count of 30 excludes opportunities that would require new
analysis infrastructure; evaluating such opportunities would also require
accounting for compile-time and maintenance costs.

The discussions below explain a few representative cases rather than enumerate
all 30 changes.

\paragraph{Weak guards and correctness repairs.}
MLIR's affine loop-fusion pass must determine which iterations of a producer
supply values to a consumer. Its \texttt{detectAsMod} helper recognizes a
relation of the form $n\bmod d$ and removes the remainder operation when the
result is known to equal $n$. For MLIR's nonnegative remainder with $d>0$,
however,
Theorem~\ref{thm:zero-quotient} requires the complete guard
$0\leq n<d$; the implementation checked only $n<d$. Thus $n=-1,d=4$ passed
the guard even though $-1\bmod4=3$, not $-1$.

The negative value is reachable in ordinary MLIR, not merely a mathematical
counterexample. In the reproducer, a consumer loop variable $r$ ranges from
$-4$ through $-1$, while constant offsets keep every array access in bounds.
The dependence calculation needs $r\bmod4$ to select producer iterations
$0$ through $3$. Replacing it with $r$ gives the wrong fusion slice and makes
the fused program access outside a one-element temporary buffer. The patch
asks the existing constraint system for the lower bound as well as the upper
bound and removes the remainder only after proving both inequalities.

LLVM's DirectX backend had a different weak guard while flattening nested
shader arrays into one-dimensional arrays. To convert a chain of byte offsets
into an index for four-byte elements, the old pass divided each offset before
adding. The supplied reproducer uses successive byte offsets $4i+1$ and $3$.
At $i=0$, the old pass selects element $0$ by computing $1/4+3/4$, although
the combined byte offset $4$ denotes element $1$. The discarded remainders add
to $4$ and carry into the next element, violating the no-carry condition of
Theorem~\ref{thm:addition-no-carry}. The repair keeps the old fast path for
individually aligned terms;
otherwise it adds the byte offsets first, uses LLVM's existing known-bit query
to prove that the total is aligned, and divides once. If alignment of an
observable access cannot be proved, the pass reports it as unsupported rather
than rounding it to the wrong element.

\paragraph{Strong guards and missed optimizations.}
LLVM's InstCombine simplifier distributes signed division over
$X\cdot d+c$, but the existing rule requires $d\mid c$. That condition makes
the residual remainder zero, yet Theorem~\ref{thm:addition-exact-addend} gives
a second exact case: for truncating division, the transformation
\[
  (X\cdot d+c)\tdiv d = X+(c\tdiv d)
\]
also holds when the complete dividend $X\cdot d+c$ has the same sign as $c$.
For $X=1,c=10,d=4$, both sides are $3$ even though $4\nmid10$. The sign
condition is necessary: with $X=-3$, the left side is $-2\tdiv4=0$, whereas
the proposed right side is $-3+(10\tdiv4)=-1$. The patch uses LLVM's existing
known-sign query to accept the first case and reject the second. The matched
multiplication and addition already carry no-signed-wrap guarantees, so the
change extends one local rule without adding an analysis or pass.

Successive division supplies a second, deceptively familiar example. MLIR
left $(x/b)/c$ as two operations even when $b$ and $c$ were constants.
Theorem~\ref{thm:successive-division} states that truncating division permits
the direct reassociation
\[
  (x\tdiv b)\tdiv c=x\tdiv(bc)
\]
for every nonzero $b$ and $c$. Thus
$(17\tdiv(-3))\tdiv(-2)=2=17\tdiv6$. The same unqualified rule is false for
directed rounding: under floor division,
$(5\fdiv2)\fdiv(-2)=-1$ but $5\fdiv(-4)=-2$. For signed floor and ceiling
division, the direct form therefore requires a positive outer divisor $c$,
apart from the rounding-free cases $b=\mathord\pm1$. The patch adds one shared
local fold for MLIR's integer-division operations, applies the appropriate
profile condition, and requires the combined divisor $bc$ to be representable.
It reuses the operation kind and constants already at the fold site and adds no
range analysis, solver, or pass.

%% file: sections/05-catalogue-in-compiler.tex
\section{Catalogue-Driven Compiler Design}
\label{sec:integration}

The compiler audit compares existing transformations with the catalogue.
The catalogue itself grew out of a different task: building
the scalar expression simplifier in \nvFuserLink. \nvFuser is a compiler that
fuses tensor operations into GPU kernels, generating expressions that map
GPU threads to tensor elements and determine which memory accesses are
valid. Division and remainder occur throughout these expressions.
Simplifying them requires knowing which algebraic identities are valid for
integer division and what conditions each rewrite needs.

The early results appeared in a public note
\cite{nvfuser_integer_division_note2024}. The released simplifier already
uses several of these laws for truncating division. This paper builds on
that work by bringing the laws for the four division conventions into a
single catalogue. It extends the earlier results and formalizes the laws
and their proofs in Lean.

This section explains how the algebra is used in \nvFuser. It begins
with the indexing problem that creates the need for simplification, then
describes how the simplifier turns the laws into rewrites, checks their
conditions, and combines them. The final subsection asks how these simplifications
affect compiler decisions, generated code, and execution, and how much
compilation time they cost.

\subsection{Why nvFuser needs expression simplification}
\label{sec:index-simplification-need}

\nvFuser{}'s expression simplifier grew from the needs of matmul indexing, where
an address passes through tiled and swizzled layouts before reaching a load
or store. Division and remainder can obscure an address's linear dependence
on a loop index. Simplification exposes that structure, and index hoisting
moves the loop-invariant base outside that loop. The resulting CUDA code
makes the linear dependence explicit, allowing the downstream CUDA compiler,
NVCC or NVRTC, to optimize the memory accesses further.

The main loop is performance-critical in matmul: it repeatedly loads operand
fragments and executes matrix multiply--accumulate (MMA) instructions.
The following normalized fragments show how a generated kernel loads its
left operand from shared memory into registers with \texttt{ldmatrix}.
Here \texttt{smem} is the byte address of the current shared-memory buffer,
$0\leq\mathtt{threadIdx.x}<32$, and $0\leq\mathtt{threadIdx.z}<4$.
The value $h\in\{0,1\}$ selects one of two reduction substeps and is fixed
during this loop. The helper \texttt{ldmatrix4} loads the register group
\texttt{A[j]} that feeds \texttt{mma.sync}; register casts and copies are
omitted.
\begin{lstlisting}[language=C++]
auto x = threadIdx.x, z = threadIdx.z;
auto t = x%16 + 64*z;
auto q = x/16 + 2*h;
auto b = smem + 64*(q/4);
#pragma unroll
for (int j = 0; j < 4; ++j) {
  auto p = t + 16*j;
  auto r = p/2;
  auto addr = b + 512*(r/4) + 128*(r%4)
            + 64*(p%2)
            + 16*((q%4)^(r%4));
  ldmatrix4(A[j], addr);
}
\end{lstlisting}

The bitwise XOR implements the shared-memory swizzle. Simplification
separates the load-loop index $j$ from the division, remainder, and XOR
expressions. Index hoisting then places their contribution in a base
computed before the loop:
\begin{lstlisting}[language=C++]
auto r = t/2;
auto base = b + 512*(r/4) + 128*(r%4)
          + 64*(t%2) + 16*((q%4)^(r%4));
#pragma unroll
for (int j = 0; j < 4; ++j) {
  ldmatrix4(A[j], base + 1024*j);
}
\end{lstlisting}
The shared-memory byte address is now explicitly linear in the operand-load
index $j$: \texttt{base+1024*j}. The XOR remains in the loop-invariant base.

For this FP16 matmul with $(M,N,K)=(504,136,248)$ on an RTX~4090,
median device time is $8.50\,\mu\mathrm{s}$ with full simplification and
$51.8\,\mu\mathrm{s}$ when the six division-related simplification passes
are disabled, a $6.10\times$ speedup. The six passes also rewrite other
addresses and predicates in the kernel.

The need to reason about index expressions extends beyond matmul. In other
parts of lowering, \nvFuser{} has to establish which memory accesses are safe
and whether an access pattern meets the requirements of a GPU instruction.

For example, consider a pointwise kernel that compares each element of an
$M\times N$ matrix with a value shared by its row. The matrix uses a flat
index $i$, and the vector uses the row index $i\tdiv N$. To keep both reads
in bounds, the compiler can emit the predicate $(i\tdiv N<M)\land(i<MN)$,
with a check for each read. The two checks make the predicate harder to
read, and the row check is redundant. For $i\geq 0$ and $N>0$,
Theorem~\ref{thm:quotient-order} says that $i\tdiv N<M$ is equivalent to
$i<MN$. Making the predicate easier to read therefore amounts to simplifying
the conjunction to $i<MN$.

Another example arises when a kernel needs to process a matrix product on
NVIDIA Blackwell. Matrix instructions can accumulate the result in tensor
memory (TMEM), an on-chip array whose rows are called lanes. To apply a cast
before storing the result, for example, the kernel can load a tile from TMEM
into registers with a single instruction executed by all 32 threads of a
warp. In one load pattern, thread~0 receives data from TMEM lane $b$,
thread~1 from lane $b+1$, and so on~\cite{nvidia2025_ptx_isa}.
Before emitting this load, \nvFuser{} needs to prove that its layout
assigns consecutive TMEM lanes to successive threads. The layout's splits
and merges give an expression $\ell(t)$ for the lane assigned to thread
$t$. The required mapping is equivalent to $\ell(t)=b+t$ for a base $b$
fixed within the warp, so the proof reduces to simplifying $\ell(t)$ to
that form.

Similar questions arise earlier in compilation. When a reshape leaves one
dimension unspecified, the compiler needs to infer its extent from a
quotient of symbolic sizes. To decide whether to redistribute a tensor
across devices, it may need to prove that two index expressions assign
each element to the same device. These examples are a small sample. A tensor
compiler such as \nvFuser{} works with symbolic expressions for shapes,
layouts, and indices from the time it builds the tensor graph to the time
it emits GPU code. Expression simplification is a basic capability for
reasoning about those expressions throughout compilation.

\subsection{Constructing a conditional expression simplifier}
\label{sec:simplifier-design}

The entry point to \nvFuser{}'s scalar expression simplifier is
\texttt{simplifyExpr}. Its simplified signature follows.
\begin{lstlisting}[language=C++]
Val* simplifyExpr(
    Val* value,
    std::vector<Val*> assumptions = {});
\end{lstlisting}

The function takes the root of a scalar expression as \texttt{value} and
returns the root of the rewritten expression. The optional
\texttt{assumptions} argument holds facts known at the call site, such as
bounds on loop and parallel indices. For example, to simplify an expression
inside a \texttt{for} loop with $N$ iterations indexed by $i=0,\ldots,N-1$,
the caller can pass $0\leq i<N$. The simplifier combines these assumptions
with its axioms, such as $\mathtt{threadIdx.x}<\mathtt{blockDim.x}$, a bound
guaranteed by CUDA. When a rewrite relies on a catalogue theorem, the
simplifier uses these facts to check whether the theorem's conditions hold.

\noindent\begin{minipage}{\columnwidth}
\subsubsection{The \texttt{simplifyExpr} loop}
\label{sec:simplifier-loop}

Given the expression and the available facts, \texttt{simplifyExpr} runs the
following loop.
\begin{lstlisting}[language=C++]
while (true) {
  value = flatten(value);
  if (reduce(value, assumptions)) continue;
  if (expose(value, assumptions)) continue;
  if (expand(value)) continue;
  return rebuild(value);
}
\end{lstlisting}
\end{minipage}

Each iteration starts with Flatten, which gathers the operands of an addition
or multiplication chain into a single node. Reduce then tries rewrites that
have an immediate benefit. If Reduce has no more work, Expose looks for a
rewrite that makes a specific reduction possible. If neither phase makes a
change, Expand tries distributing a product over a sum, which can open up
further reductions. Each phase runs one or more passes over the whole
expression. After the phase finishes, the loop restarts at Flatten if the
expression has changed, so earlier phases can act on the result.
If none makes a change, Rebuild converts the temporary nodes back to binary
trees and returns the result.

\noindent\textbf{Flatten.}
The integers form a commutative monoid under addition and under
multiplication. Each operation has an identity, and associativity and
commutativity make the value of a chain independent of grouping and order.
For example,
\[
  a+(b+c)=b+(a+c),
  \qquad
  (ab)c=b(ac).
\]
A binary expression tree records a particular order and grouping. In
$a+(b+c)$, for example, $b$ is nested one level deeper than $a$. A rewrite
looking for a particular addend or factor may need to search through
several nodes to find it.

To let a rule match the whole chain at once, \nvFuser{} uses a single
temporary $n$-ary IR node for each chain, called \texttt{FlattenedAdd} for a
sum and \texttt{FlattenedMul} for a product. For equality and rule matching,
the operands form a multiset, so their order is irrelevant.

Flatten merges nested nodes for the same operation. For example,
\[
  \mathtt{FlattenedAdd}(a,b,c+d)
  \;\longrightarrow\;
  \mathtt{FlattenedAdd}(a,b,c,d).
\]
A rewrite can introduce a nested term like $c+d$ into a chain that was
already flat, so the loop starts each iteration by flattening again.

\noindent\textbf{Reduce.}
Reduce applies rewrites whose benefit is immediate once their side
conditions hold. The \texttt{eliminateTrivial\allowbreak Computation} pass
performs ordinary cleanup, including constant folding and identities such
as $a+0\longrightarrow a$. It also uses bounds to eliminate quotient or
remainder operations (Theorem~\ref{thm:zero-quotient}).

The \texttt{simplifyDivisibleDivMod} pass removes exact remainders
(Theorem~\ref{thm:exact-divisibility}) and simplifies exact quotients using
sign and homogeneity identities
(Theorems~\ref{thm:negating-operands} and~\ref{thm:homogeneity-exact}).
The \texttt{cancelDivMod} pass cancels common factors
(Theorems~\ref{thm:common-factor-cancellation}
and~\ref{thm:division-exact-quotient}, the latter in reverse) and combines
nested quotients (Theorem~\ref{thm:successive-division}).
The \texttt{fundamental\allowbreak Division\allowbreak With\allowbreak Remainder\allowbreak Property}
pass reconstructs
the dividend using the defining quotient--remainder relation
(Table~\ref{tab:division-definitions}), while
\texttt{convertDivToMul\allowbreak InPredicate} uses quotient order to remove division
from comparisons (Theorem~\ref{thm:quotient-order}).

Note that an immediate benefit need not come from reducing the number of operations.
For example, common-factor cancellation
(Theorem~\ref{thm:common-factor-cancellation}) gives
\[
  (6x)\trem18\longrightarrow6(x\trem3).
\]
The number of operations is unchanged, but moving the factor outside the
remainder makes divisibility by six explicit to later analyses. This benefit
does not depend on another rewrite.

\noindent\textbf{Expose.}
When Reduce has exhausted its rewrites, Expose looks for a way to make another
Reduce step possible. Its own rewrite may make the expression more
complicated, so Expose takes that step only when it can establish that Reduce
will apply to the result and that the two steps together will improve the
original expression. The catalogue's addition laws provide such opportunities
for quotients and remainders of sums. Addition without carry
(Theorem~\ref{thm:addition-no-carry}) characterizes when a quotient of a sum
can be separated. The \texttt{distributeDivisibleDivMod} pass uses the
exact-addend special case (Theorem~\ref{thm:addition-exact-addend}), while
\texttt{distributeGcdRemainderDivMod} uses the shared-factor special case
(Theorem~\ref{thm:addition-shared-factor}). Both handle quotients and
remainders.
For example, when $i\geq0$,
\[
  (3i+2)\trem6\longrightarrow(3i)\trem6+2
    \longrightarrow3(i\trem2)+2.
\]
The first step moves the bounded addend outside the remainder; the second
cancels the common factor.

\noindent\textbf{Expand.}
Expand applies ordinary distributivity to one sum inside a product and returns
one product per addend. For example,
\[
  2x(a+b+c)\longrightarrow2xa+2xb+2xc.
\]
Expansion comes last because its benefit is uncertain: it can expose further
optimizations, but also makes expressions larger. The loop therefore exhausts
Reduce and Expose first, then retries them after each expansion. Measurements
on \nvFuser{}'s use cases favored enabling expansion over disabling it, with
no uncontrolled expression growth observed. This is an empirical choice for
\nvFuser{}; other compilers may face a different trade-off.

\noindent\textbf{Rebuild.}
When no rewrite phase changes the expression, Rebuild converts flattened
nodes such as \texttt{FlattenedAdd} and \texttt{FlattenedMul} back into
binary expression trees and returns the result.

\noindent\textbf{Convergence.}
For most equalities used in \nvFuser{}, the compiler's needs already
determine which of the two forms is better. The simplifier can therefore
be organized around moving expressions toward better forms, with each
rule given a direction that serves this goal. Reduce improves the form
directly, whereas a catalogue rule in Expose takes an intermediate step
only when it can establish that Reduce will turn the intermediate result
into a better form. The rule directions are chosen together: each Reduce
step and each Expose--Reduce pair must preserve the progress made by other
rules toward the same preferred forms. This prevents the two phases from
undoing one another's work and makes them converge.
Convergence with Expand is less certain,
but in \nvFuser{} experiments the loop terminated on all tested workloads
without uncontrolled expression growth. This directed approach is simple
and efficient when the application makes the preferred forms clear;
equality saturation offers a broader search over equivalent
forms~\cite{tate2009_equality_saturation}.

\begin{table*}[t]
  \caption{A simplifier call from its initial expression to its result.
  Each row records one successful arithmetic pass and its phase in the
  \texttt{simplifyExpr} loop.}
  \label{tab:cleanup-chain}
  \centering
  \small
  \renewcommand{\arraystretch}{1.0}
  \setlength{\tabcolsep}{3pt}
  \begin{tabularx}{\textwidth}{@{}llll>{\raggedright\arraybackslash}X@{}}
    \toprule
    Before & After & Theorem & Phase & Conditions checked \\
    \midrule
    $((8i+j)\trem128)\tdiv8$
      & $((8i)\trem128+j)\tdiv8$
      & \ref{thm:addition-shared-factor}
      & Expose
      & $128\ne0$, $8\mid8i$, $8\mid128$,
        $8i\geq0$, $j\geq0$, $-8<j<8$ \\
    $((8i)\trem128+j)\tdiv8$
      & $(8(i\trem16)+j)\tdiv8$
      & \ref{thm:common-factor-cancellation}
      & Reduce
      & $8\mid8i$, $8\mid128$, $8\ne0$ \\
    $(8(i\trem16)+j)\tdiv8$
      & $(i\trem16)+(j\tdiv8)$
      & \ref{thm:addition-exact-addend}, \ref{thm:homogeneity-exact}
      & Expose
      & $8\ne0$, $8\mid8(i\trem16)$,
        $8(i\trem16)\geq0$, $j\geq0$ \\
    $(i\trem16)+(j\tdiv8)$
      & $(i\trem16)+0$
      & \ref{thm:zero-quotient}
      & Reduce
      & $-8<j<8$ \\
    $(i\trem16)+0$
      & $i\trem16$
      & $a+0=a$
      & Reduce
      & None \\
    \bottomrule
  \end{tabularx}
\end{table*}

\subsubsection{Checking theorem conditions}

Many equalities in the catalogue hold only when their operands satisfy
certain conditions. Before applying one of these equalities as a rewrite,
the simplifier must establish those conditions. \nvFuser{} uses a prover
for this task, drawing on the caller's assumptions and the simplifier's
axioms. These facts form the context for its queries. For sign and comparison
queries, built-in inference rules reduce the requested fact to simpler
queries that the prover answers recursively.

One family of inference rules derives the sign of an expression from the
signs of its operands. For a sum or product, the prover can establish
nonnegativity by recursively checking that every operand is nonnegative.
A nonnegative numerator and a positive divisor similarly suffice to
establish that a truncating quotient or remainder is nonnegative.
\[
\begin{aligned}
  a\geq0,\ b\geq0
    &\ \Longrightarrow\ a+b\geq0,\quad ab\geq0,\\
  a\geq0,\ b>0
    &\ \Longrightarrow\ a\tdiv b\geq0,\quad a\trem b\geq0.
\end{aligned}
\]
For example, with $j\geq0$ in the context, proving $3j\geq0$ reduces
to the queries $3\geq0$ and $j\geq0$. Constant evaluation answers the
first, and the context answers the second.

For a comparison query $x<y$ or $x\leq y$, the prover tries to connect
$x$ to $y$ through known inequalities. It recursively checks the missing
links, using constant evaluation and properties of the expressions to
establish them. A strict conclusion requires at least one strict link in
this chain. For example, suppose the context contains $16\leq N$, and
the prover is asked whether $i\trem16<N$. The known inequality already
connects $16$ to $N$. To complete the chain, the prover recursively asks
whether $i\trem16<16$. A built-in rule for truncating remainder answers
this subquery. Dividing by $16$ leaves a remainder whose magnitude is
less than $16$, so the required strict upper bound holds. Combining it
with the context fact gives
\[
  i\trem16<16\leq N.
\]
The first link is strict, so this chain establishes the requested strict
comparison.

To prove $y\mid x$, the prover tries to construct an integer expression
$k$ such that $x=ky$. It first factors both operands, extracting common
factors from sums and remainder expressions where possible. It then checks
that the constant coefficient of $x$ is divisible by that of $y$ and
divides them exactly. For each symbolic factor of $y$, it finds and cancels
one matching factor in $x$. If the coefficient division is inexact or any
factor cannot be cancelled, divisibility remains unproved. Otherwise,
the constant quotient and the uncancelled factors of $x$ form $k$.

For example, to prove $4a\mid(12ab+8ac)$, factorization first rewrites
the sum as $4a(3b+2c)$. The constant coefficients divide exactly, giving
$4/4=1$, and the common symbolic factor $a$ cancels. What remains is
$k=3b+2c$, establishing $12ab+8ac=(3b+2c)(4a)$.

Comparison results are cached, and strict-inequality queries limit
recursive transitivity to two levels. A query returns false when it cannot
establish a condition, so the rewrite is skipped.

\subsubsection{Integer types and arithmetic assumptions}
\label{sec:simplifier-integer-types}

The conditions above describe arithmetic over mathematical integers. In the
compiler, the expressions are evaluated in finite-width integer types, so
applying the same rewrites also requires their intermediate results to fit
in those types. For example, \texttt{cancelDivMod} can combine
$(x\tdiv b)\tdiv c$ into $x\tdiv(bc)$ when both divisors are constants.
The \texttt{convertDivToMulInPredicate} rewrite can replace
$i\tdiv d<D$ with $i<Dd$ after checking its divisor and sign conditions.
Both replacement expressions require a representable product even when
each factor fits.

\nvFuser{} is a tensor compiler, and most scalar expressions it simplifies
describe tensor indices, access predicates, or shapes. Their ranges are
tied to the tensor dimensions and layouts. In common indexing patterns,
the factors come from distinct logical dimensions of one nonempty tensor.
Their product is bounded by that tensor's element count and fits whenever
the count fits the arithmetic type.
\nvFuser{} chooses signed 32- or 64-bit indexing before scheduling based on
tensor offsets computed from sizes and strides, leaving an extra bit of
headroom for 32-bit indices.
The two rules above perform no separate product-overflow check.
They assume representable intermediates, and the Lean proofs establish the
identities over mathematical integers.

We audited \mbox{133,555} matched product occurrences in compilation logs from
\mbox{22,375} test and benchmark cases. Of these, \mbox{117,439} have two
literal factors and fit in signed 32 bits. Both factors are at most 32
in $87\%$ of these products. For example, a tiled matrix multiplication
lays out each warp as eight rows of four threads. Dividing the thread
index by 4 and then 8 gives the warp index. The rewrite combines these
divisors into 32.
Tensor shapes give bounds for all but one of the remaining \mbox{16,116}
symbolic products. For example, a tiled transpose bounds a block
coordinate by $M\lceil N/32\rceil\le MN$, where $M$ and $N$ are extents
of two distinct axes of the same nonempty tensor. All values and bounds
computed from the recorded inputs fit in signed 32 bits. The remaining
occurrence comes from a C++ unit test that supplies only a symbolic
expression.

\subsubsection{A simplification example}

A scalar simplification test in \nvFuser{} shows how one rewrite enables
the next. The rewrites use the caller facts $i\geq0$ and $0\leq j<8$.
\begin{equation}
\begin{aligned}
 ((8i+j)\trem128)\tdiv8
 &\longrightarrow ((8i)\trem128+j)\tdiv8 \\
 &\longrightarrow (8(i\trem16)+j)\tdiv8 \\
 &\longrightarrow (i\trem16)+(j\tdiv8) \\
 &\longrightarrow (i\trem16)+0 \\
 &\longrightarrow i\trem16.
\end{aligned}
\label{eq:cleanup-chain}
\end{equation}

Table~\ref{tab:cleanup-chain} records the five successful arithmetic passes.
In the first Expose step,
sign propagation gives $8i\geq0$, while the caller's bounds give $j\geq0$
and $-8<j<8$. These facts establish the sufficient nonnegative case of the
shared-factor window rule, allowing Expose to move $j$ outside the remainder.
Reduce then cancels the common factor eight.

The third row requires another sign query. The prover derives
$i\trem16\geq0$ structurally from $i\geq0$ and $16>0$, and factor
cancellation proves $8\mid8(i\trem16)$. Together with $j\geq0$, these facts
allow Expose to separate the outer quotient using the exact-addend theorem
(Theorem~\ref{thm:addition-exact-addend}). It simplifies the exact quotient
by homogeneity (Theorem~\ref{thm:homogeneity-exact}) while constructing
the replacement, so both theorems apply within the same pass.

Finally, the bounds on $j$ establish $j\tdiv8=0$. A traversal does not descend
into its newly created replacement, so the resulting $+0$ is removed by a
later traversal.

\FloatBarrier
\subsection{Effects and costs}
\label{sec:simplifier-effects}

We compare full expression simplification (Full) with a configuration
(Ablated) that disables six quotient--remainder passes from
Section~\ref{sec:simplifier-loop}. Ordinary expression simplification,
including \texttt{eliminateTrivial\allowbreak Computation}, remains enabled
in Ablated. Compiler
queries that explicitly request full simplification continue to receive it.
All measurements use an RTX~4090, with inputs and compiler arguments held
fixed between Full and Ablated.
The study covers 658 tensor programs spanning eleven scheduling and
execution paths, including fifteen matmul configurations.

\subsubsection{Matmul performance}

The fifteen matmul configurations vary in matrix size and layout and include
the example in Section~\ref{sec:index-simplification-need}. Full and Ablated
are each measured in five separate processes.
Each process measures ten CUDA Graph replays, each containing twenty executions of the
compiled program. Device time is the median replay time divided by twenty.
A configuration's speedup is the median of its five paired
Ablated-to-Full time ratios. The resulting speedups range from
$1.16\times$ to $6.10\times$, with a median of $2.36\times$.

For the example in Section~\ref{sec:index-simplification-need}, both versions contain
96 matrix multiply--accumulate instructions, but Full has 1,605 static
machine instructions, compared with 11,449 under Ablated. Full uses
240 registers and no stack frame; Ablated uses 255 registers
and a 2,736-byte stack frame, with additional local-memory loads and stores.
Thus, the same matrix-multiply work is embedded in substantially different
machine code. These are whole-kernel effects: Full and Ablated differ in
other addresses and predicates as well as the operand address shown in
Section~\ref{sec:index-simplification-need}.

\subsubsection{Index hoisting beyond matmul}

Similar obstacles to index hoisting arise in other kernels. For example,
a kernel that transposes two inputs loads elements in eight-element loops.
In Ablated, its load addresses contain the quotient and
remainder of $t+128u$ inside the loop, where $t=\mathtt{threadIdx.x}$ and
$u$ is the loop index. For nonnegative $t$ and $u$, these expressions simplify
to
\[
\begin{aligned}
  (t+128u)\tdiv32 &= (t\tdiv32)+4u,\\
  (t+128u)\trem32 &= t\trem32.
\end{aligned}
\]
Full computes the thread quotient and remainder before the loops and uses
linear increments inside them. The program's executable text shrinks from
23,296 to 11,264 bytes. Its median device time under Full is
$2.48\,\mu\mathrm{s}$, with a median paired speedup of $1.14\times$;
the five paired speedups range from $1.12\times$ to $1.15\times$.

Another example occurs in a broadcast-and-reduction program with bfloat16
inputs of shapes
$(128,1024)$ and $(128)$. The reduction kernel loads four consecutive
elements in an unrolled loop. Let $\ell$ be the lane within this group,
$0\leq\ell<4$, and let $s\geq0$ be the vector index, fixed during that loop.
A normalized form of the row-index calculation is
\[
  (4s+\ell)\tdiv1024
  \;\longrightarrow\; (4s)\tdiv1024
  \;\longrightarrow\; s\tdiv256.
\]
The bounded-addend rule removes $\ell$, and factor cancellation removes the
common factor four. Although $\ell$ never changes the quotient's value, its
presence in the original expression makes the calculation appear to depend
on the lane loop. The hoisting analysis simplifies the expression before
choosing a scope from its remaining dependencies. It can therefore place
$s\tdiv256$ before the loop. In Ablated, the lane-dependent quotient
remains in the load-address calculations inside the loop.

\subsubsection{Generated code size}

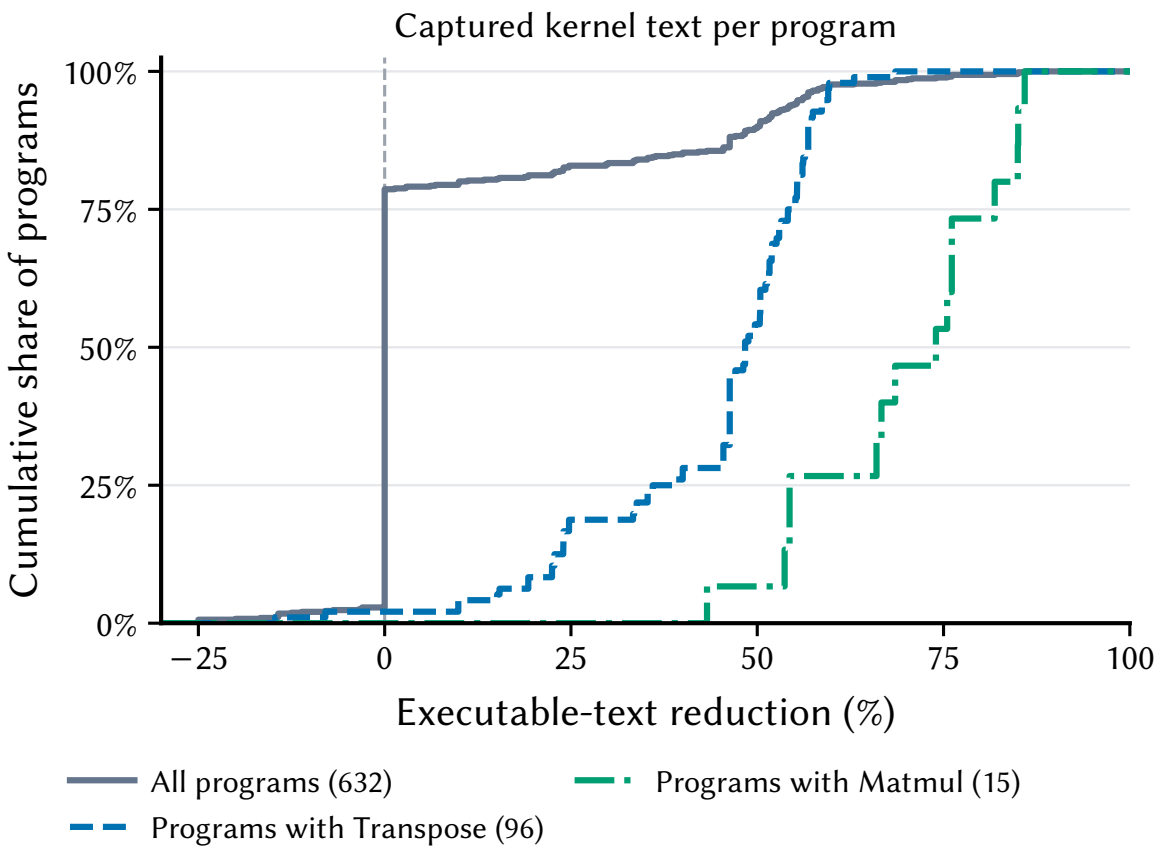
\begin{figure}[!htb]
  \centering
  \resizebox{.97\columnwidth}{!}{\input{figures/code-size-distribution.pgf}}
  \caption{Cumulative distribution of executable-code reduction under Full
  relative to Ablated. Sizes sum the captured kernels in each
  program; external code is excluded. Positive values mean smaller code.
  The Matmul and Transpose curves show subsets of the 632 programs with
  captured kernels.}
  \label{fig:simplifier-code-size}
\end{figure}

Figure~\ref{fig:simplifier-code-size} shows executable-code size changes across
the 632 programs with captured kernels. Full produces smaller code in 135 programs,
the same size in 479, and larger code in 18. All fifteen matmul programs have
smaller code, with a median reduction of $73.98\%$. Among the 96 programs
containing a Transpose stage, 94 have smaller code, with a median reduction
of $48.37\%$.

For Transpose, runtime improvements are more modest than code-size changes:
the median paired device speedup across these 96 programs is $1.023\times$.

\subsubsection{Compilation cost}

\begin{figure}[!htb]
  \centering
  \resizebox{.95\columnwidth}{!}{\input{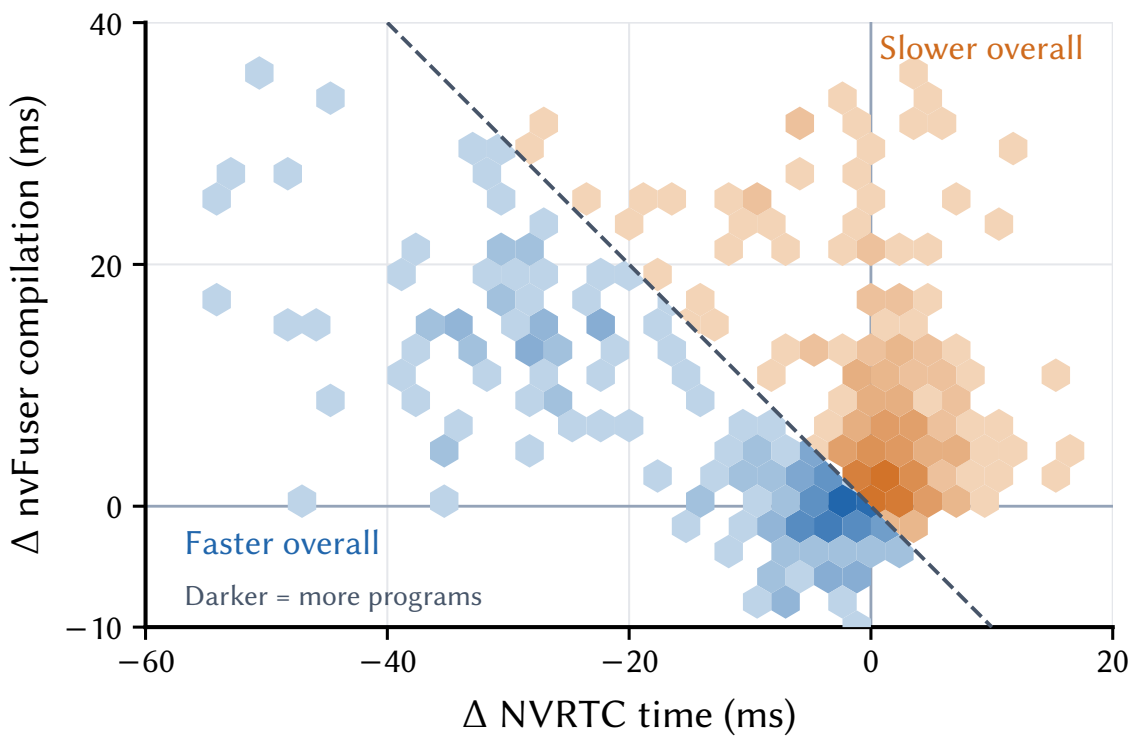}}
  \caption{Compilation-time changes, Full minus Ablated, grouped
  into hexagonal bins. The plot shows 612 programs; the remaining 46 fall
  outside the displayed window. All 658 programs are retained in the analysis.
  Blue indicates lower total compilation time; orange indicates higher time.
  Darker shades indicate more programs, on a shared logarithmic count scale.
  The dashed line \mbox{$x+y=0$} marks unchanged total compilation time.}
  \label{fig:simplifier-cost-tradeoff}
\end{figure}

We split total compilation time, from IR construction until the program is
ready, into time spent in
NVRTC and the remaining \nvFuser{} compilation work. Both components come
from the same instrumented run. Figure~\ref{fig:simplifier-cost-tradeoff} shows their mean
Full-minus-Ablated changes across five paired runs for each of the 658 programs.
For programs in the upper-left region, enabling the six passes adds time to
\nvFuser{} compilation but saves time in NVRTC. Below the dashed line, the
total compilation time decreases; above it, the total increases.

%% file: figures/code-size-distribution.pgf
\begingroup%
\makeatletter%
\begin{pgfpicture}%
\pgfpathrectangle{\pgfpointorigin}{\pgfqpoint{3.320000in}{2.400000in}}%
\pgfusepath{use as bounding box, clip}%
\begin{pgfscope}%
\pgfsetbuttcap%
\pgfsetmiterjoin%
\definecolor{currentfill}{rgb}{1.000000,1.000000,1.000000}%
\pgfsetfillcolor{currentfill}%
\pgfsetlinewidth{0.000000pt}%
\definecolor{currentstroke}{rgb}{1.000000,1.000000,1.000000}%
\pgfsetstrokecolor{currentstroke}%
\pgfsetdash{}{0pt}%
\pgfpathmoveto{\pgfqpoint{0.000000in}{0.000000in}}%
\pgfpathlineto{\pgfqpoint{3.320000in}{0.000000in}}%
\pgfpathlineto{\pgfqpoint{3.320000in}{2.400000in}}%
\pgfpathlineto{\pgfqpoint{0.000000in}{2.400000in}}%
\pgfpathlineto{\pgfqpoint{0.000000in}{0.000000in}}%
\pgfpathclose%
\pgfusepath{fill}%
\end{pgfscope}%
\begin{pgfscope}%
\pgfsetbuttcap%
\pgfsetmiterjoin%
\definecolor{currentfill}{rgb}{1.000000,1.000000,1.000000}%
\pgfsetfillcolor{currentfill}%
\pgfsetlinewidth{0.000000pt}%
\definecolor{currentstroke}{rgb}{0.000000,0.000000,0.000000}%
\pgfsetstrokecolor{currentstroke}%
\pgfsetstrokeopacity{0.000000}%
\pgfsetdash{}{0pt}%
\pgfpathmoveto{\pgfqpoint{0.630800in}{0.648000in}}%
\pgfpathlineto{\pgfqpoint{3.220400in}{0.648000in}}%
\pgfpathlineto{\pgfqpoint{3.220400in}{2.160000in}}%
\pgfpathlineto{\pgfqpoint{0.630800in}{2.160000in}}%
\pgfpathlineto{\pgfqpoint{0.630800in}{0.648000in}}%
\pgfpathclose%
\pgfusepath{fill}%
\end{pgfscope}%
\begin{pgfscope}%
\pgfsetbuttcap%
\pgfsetroundjoin%
\definecolor{currentfill}{rgb}{0.000000,0.000000,0.000000}%
\pgfsetfillcolor{currentfill}%
\pgfsetlinewidth{0.602250pt}%
\definecolor{currentstroke}{rgb}{0.000000,0.000000,0.000000}%
\pgfsetstrokecolor{currentstroke}%
\pgfsetdash{}{0pt}%
\pgfsys@defobject{currentmarker}{\pgfqpoint{0.000000in}{-0.034722in}}{\pgfqpoint{0.000000in}{0.000000in}}{%
\pgfpathmoveto{\pgfqpoint{0.000000in}{0.000000in}}%
\pgfpathlineto{\pgfqpoint{0.000000in}{-0.034722in}}%
\pgfusepath{stroke,fill}%
}%
\begin{pgfscope}%
\pgfsys@transformshift{0.730400in}{0.648000in}%
\pgfsys@useobject{currentmarker}{}%
\end{pgfscope}%
\end{pgfscope}%
\begin{pgfscope}%
\definecolor{textcolor}{rgb}{0.000000,0.000000,0.000000}%
\pgfsetstrokecolor{textcolor}%
\pgfsetfillcolor{textcolor}%
\pgftext[x=0.730400in,y=0.585500in,,top]{\color{textcolor}{\sffamily\fontsize{7.000000}{8.400000}\selectfont\catcode`\^=\active\def^{\ifmmode\sp\else\^{}\fi}\catcode`\%=\active\def
\end{pgfscope}%
\begin{pgfscope}%
\pgfsetbuttcap%
\pgfsetroundjoin%
\definecolor{currentfill}{rgb}{0.000000,0.000000,0.000000}%
\pgfsetfillcolor{currentfill}%
\pgfsetlinewidth{0.602250pt}%
\definecolor{currentstroke}{rgb}{0.000000,0.000000,0.000000}%
\pgfsetstrokecolor{currentstroke}%
\pgfsetdash{}{0pt}%
\pgfsys@defobject{currentmarker}{\pgfqpoint{0.000000in}{-0.034722in}}{\pgfqpoint{0.000000in}{0.000000in}}{%
\pgfpathmoveto{\pgfqpoint{0.000000in}{0.000000in}}%
\pgfpathlineto{\pgfqpoint{0.000000in}{-0.034722in}}%
\pgfusepath{stroke,fill}%
}%
\begin{pgfscope}%
\pgfsys@transformshift{1.228400in}{0.648000in}%
\pgfsys@useobject{currentmarker}{}%
\end{pgfscope}%
\end{pgfscope}%
\begin{pgfscope}%
\definecolor{textcolor}{rgb}{0.000000,0.000000,0.000000}%
\pgfsetstrokecolor{textcolor}%
\pgfsetfillcolor{textcolor}%
\pgftext[x=1.228400in,y=0.585500in,,top]{\color{textcolor}{\sffamily\fontsize{7.000000}{8.400000}\selectfont\catcode`\^=\active\def^{\ifmmode\sp\else\^{}\fi}\catcode`\%=\active\def
\end{pgfscope}%
\begin{pgfscope}%
\pgfsetbuttcap%
\pgfsetroundjoin%
\definecolor{currentfill}{rgb}{0.000000,0.000000,0.000000}%
\pgfsetfillcolor{currentfill}%
\pgfsetlinewidth{0.602250pt}%
\definecolor{currentstroke}{rgb}{0.000000,0.000000,0.000000}%
\pgfsetstrokecolor{currentstroke}%
\pgfsetdash{}{0pt}%
\pgfsys@defobject{currentmarker}{\pgfqpoint{0.000000in}{-0.034722in}}{\pgfqpoint{0.000000in}{0.000000in}}{%
\pgfpathmoveto{\pgfqpoint{0.000000in}{0.000000in}}%
\pgfpathlineto{\pgfqpoint{0.000000in}{-0.034722in}}%
\pgfusepath{stroke,fill}%
}%
\begin{pgfscope}%
\pgfsys@transformshift{1.726400in}{0.648000in}%
\pgfsys@useobject{currentmarker}{}%
\end{pgfscope}%
\end{pgfscope}%
\begin{pgfscope}%
\definecolor{textcolor}{rgb}{0.000000,0.000000,0.000000}%
\pgfsetstrokecolor{textcolor}%
\pgfsetfillcolor{textcolor}%
\pgftext[x=1.726400in,y=0.585500in,,top]{\color{textcolor}{\sffamily\fontsize{7.000000}{8.400000}\selectfont\catcode`\^=\active\def^{\ifmmode\sp\else\^{}\fi}\catcode`\%=\active\def
\end{pgfscope}%
\begin{pgfscope}%
\pgfsetbuttcap%
\pgfsetroundjoin%
\definecolor{currentfill}{rgb}{0.000000,0.000000,0.000000}%
\pgfsetfillcolor{currentfill}%
\pgfsetlinewidth{0.602250pt}%
\definecolor{currentstroke}{rgb}{0.000000,0.000000,0.000000}%
\pgfsetstrokecolor{currentstroke}%
\pgfsetdash{}{0pt}%
\pgfsys@defobject{currentmarker}{\pgfqpoint{0.000000in}{-0.034722in}}{\pgfqpoint{0.000000in}{0.000000in}}{%
\pgfpathmoveto{\pgfqpoint{0.000000in}{0.000000in}}%
\pgfpathlineto{\pgfqpoint{0.000000in}{-0.034722in}}%
\pgfusepath{stroke,fill}%
}%
\begin{pgfscope}%
\pgfsys@transformshift{2.224400in}{0.648000in}%
\pgfsys@useobject{currentmarker}{}%
\end{pgfscope}%
\end{pgfscope}%
\begin{pgfscope}%
\definecolor{textcolor}{rgb}{0.000000,0.000000,0.000000}%
\pgfsetstrokecolor{textcolor}%
\pgfsetfillcolor{textcolor}%
\pgftext[x=2.224400in,y=0.585500in,,top]{\color{textcolor}{\sffamily\fontsize{7.000000}{8.400000}\selectfont\catcode`\^=\active\def^{\ifmmode\sp\else\^{}\fi}\catcode`\%=\active\def
\end{pgfscope}%
\begin{pgfscope}%
\pgfsetbuttcap%
\pgfsetroundjoin%
\definecolor{currentfill}{rgb}{0.000000,0.000000,0.000000}%
\pgfsetfillcolor{currentfill}%
\pgfsetlinewidth{0.602250pt}%
\definecolor{currentstroke}{rgb}{0.000000,0.000000,0.000000}%
\pgfsetstrokecolor{currentstroke}%
\pgfsetdash{}{0pt}%
\pgfsys@defobject{currentmarker}{\pgfqpoint{0.000000in}{-0.034722in}}{\pgfqpoint{0.000000in}{0.000000in}}{%
\pgfpathmoveto{\pgfqpoint{0.000000in}{0.000000in}}%
\pgfpathlineto{\pgfqpoint{0.000000in}{-0.034722in}}%
\pgfusepath{stroke,fill}%
}%
\begin{pgfscope}%
\pgfsys@transformshift{2.722400in}{0.648000in}%
\pgfsys@useobject{currentmarker}{}%
\end{pgfscope}%
\end{pgfscope}%
\begin{pgfscope}%
\definecolor{textcolor}{rgb}{0.000000,0.000000,0.000000}%
\pgfsetstrokecolor{textcolor}%
\pgfsetfillcolor{textcolor}%
\pgftext[x=2.722400in,y=0.585500in,,top]{\color{textcolor}{\sffamily\fontsize{7.000000}{8.400000}\selectfont\catcode`\^=\active\def^{\ifmmode\sp\else\^{}\fi}\catcode`\%=\active\def
\end{pgfscope}%
\begin{pgfscope}%
\pgfsetbuttcap%
\pgfsetroundjoin%
\definecolor{currentfill}{rgb}{0.000000,0.000000,0.000000}%
\pgfsetfillcolor{currentfill}%
\pgfsetlinewidth{0.602250pt}%
\definecolor{currentstroke}{rgb}{0.000000,0.000000,0.000000}%
\pgfsetstrokecolor{currentstroke}%
\pgfsetdash{}{0pt}%
\pgfsys@defobject{currentmarker}{\pgfqpoint{0.000000in}{-0.034722in}}{\pgfqpoint{0.000000in}{0.000000in}}{%
\pgfpathmoveto{\pgfqpoint{0.000000in}{0.000000in}}%
\pgfpathlineto{\pgfqpoint{0.000000in}{-0.034722in}}%
\pgfusepath{stroke,fill}%
}%
\begin{pgfscope}%
\pgfsys@transformshift{3.220400in}{0.648000in}%
\pgfsys@useobject{currentmarker}{}%
\end{pgfscope}%
\end{pgfscope}%
\begin{pgfscope}%
\definecolor{textcolor}{rgb}{0.000000,0.000000,0.000000}%
\pgfsetstrokecolor{textcolor}%
\pgfsetfillcolor{textcolor}%
\pgftext[x=3.220400in,y=0.585500in,,top]{\color{textcolor}{\sffamily\fontsize{7.000000}{8.400000}\selectfont\catcode`\^=\active\def^{\ifmmode\sp\else\^{}\fi}\catcode`\%=\active\def
\end{pgfscope}%
\begin{pgfscope}%
\definecolor{textcolor}{rgb}{0.000000,0.000000,0.000000}%
\pgfsetstrokecolor{textcolor}%
\pgfsetfillcolor{textcolor}%
\pgftext[x=1.925600in,y=0.454632in,,top]{\color{textcolor}{\sffamily\fontsize{8.000000}{9.600000}\selectfont\catcode`\^=\active\def^{\ifmmode\sp\else\^{}\fi}\catcode`\%=\active\def
\end{pgfscope}%
\begin{pgfscope}%
\pgfpathrectangle{\pgfqpoint{0.630800in}{0.648000in}}{\pgfqpoint{2.589600in}{1.512000in}}%
\pgfusepath{clip}%
\pgfsetrectcap%
\pgfsetroundjoin%
\pgfsetlinewidth{0.451687pt}%
\definecolor{currentstroke}{rgb}{0.898039,0.905882,0.921569}%
\pgfsetstrokecolor{currentstroke}%
\pgfsetdash{}{0pt}%
\pgfpathmoveto{\pgfqpoint{0.630800in}{0.648000in}}%
\pgfpathlineto{\pgfqpoint{3.220400in}{0.648000in}}%
\pgfusepath{stroke}%
\end{pgfscope}%
\begin{pgfscope}%
\pgfsetbuttcap%
\pgfsetroundjoin%
\definecolor{currentfill}{rgb}{0.000000,0.000000,0.000000}%
\pgfsetfillcolor{currentfill}%
\pgfsetlinewidth{0.602250pt}%
\definecolor{currentstroke}{rgb}{0.000000,0.000000,0.000000}%
\pgfsetstrokecolor{currentstroke}%
\pgfsetdash{}{0pt}%
\pgfsys@defobject{currentmarker}{\pgfqpoint{-0.034722in}{0.000000in}}{\pgfqpoint{-0.000000in}{0.000000in}}{%
\pgfpathmoveto{\pgfqpoint{-0.000000in}{0.000000in}}%
\pgfpathlineto{\pgfqpoint{-0.034722in}{0.000000in}}%
\pgfusepath{stroke,fill}%
}%
\begin{pgfscope}%
\pgfsys@transformshift{0.630800in}{0.648000in}%
\pgfsys@useobject{currentmarker}{}%
\end{pgfscope}%
\end{pgfscope}%
\begin{pgfscope}%
\definecolor{textcolor}{rgb}{0.000000,0.000000,0.000000}%
\pgfsetstrokecolor{textcolor}%
\pgfsetfillcolor{textcolor}%
\pgftext[x=0.456981in, y=0.614677in, left, base]{\color{textcolor}{\sffamily\fontsize{7.000000}{8.400000}\selectfont\catcode`\^=\active\def^{\ifmmode\sp\else\^{}\fi}\catcode`\%=\active\def
\end{pgfscope}%
\begin{pgfscope}%
\pgfpathrectangle{\pgfqpoint{0.630800in}{0.648000in}}{\pgfqpoint{2.589600in}{1.512000in}}%
\pgfusepath{clip}%
\pgfsetrectcap%
\pgfsetroundjoin%
\pgfsetlinewidth{0.451687pt}%
\definecolor{currentstroke}{rgb}{0.898039,0.905882,0.921569}%
\pgfsetstrokecolor{currentstroke}%
\pgfsetdash{}{0pt}%
\pgfpathmoveto{\pgfqpoint{0.630800in}{1.016780in}}%
\pgfpathlineto{\pgfqpoint{3.220400in}{1.016780in}}%
\pgfusepath{stroke}%
\end{pgfscope}%
\begin{pgfscope}%
\pgfsetbuttcap%
\pgfsetroundjoin%
\definecolor{currentfill}{rgb}{0.000000,0.000000,0.000000}%
\pgfsetfillcolor{currentfill}%
\pgfsetlinewidth{0.602250pt}%
\definecolor{currentstroke}{rgb}{0.000000,0.000000,0.000000}%
\pgfsetstrokecolor{currentstroke}%
\pgfsetdash{}{0pt}%
\pgfsys@defobject{currentmarker}{\pgfqpoint{-0.034722in}{0.000000in}}{\pgfqpoint{-0.000000in}{0.000000in}}{%
\pgfpathmoveto{\pgfqpoint{-0.000000in}{0.000000in}}%
\pgfpathlineto{\pgfqpoint{-0.034722in}{0.000000in}}%
\pgfusepath{stroke,fill}%
}%
\begin{pgfscope}%
\pgfsys@transformshift{0.630800in}{1.016780in}%
\pgfsys@useobject{currentmarker}{}%
\end{pgfscope}%
\end{pgfscope}%
\begin{pgfscope}%
\definecolor{textcolor}{rgb}{0.000000,0.000000,0.000000}%
\pgfsetstrokecolor{textcolor}%
\pgfsetfillcolor{textcolor}%
\pgftext[x=0.411773in, y=0.983458in, left, base]{\color{textcolor}{\sffamily\fontsize{7.000000}{8.400000}\selectfont\catcode`\^=\active\def^{\ifmmode\sp\else\^{}\fi}\catcode`\%=\active\def
\end{pgfscope}%
\begin{pgfscope}%
\pgfpathrectangle{\pgfqpoint{0.630800in}{0.648000in}}{\pgfqpoint{2.589600in}{1.512000in}}%
\pgfusepath{clip}%
\pgfsetrectcap%
\pgfsetroundjoin%
\pgfsetlinewidth{0.451687pt}%
\definecolor{currentstroke}{rgb}{0.898039,0.905882,0.921569}%
\pgfsetstrokecolor{currentstroke}%
\pgfsetdash{}{0pt}%
\pgfpathmoveto{\pgfqpoint{0.630800in}{1.385561in}}%
\pgfpathlineto{\pgfqpoint{3.220400in}{1.385561in}}%
\pgfusepath{stroke}%
\end{pgfscope}%
\begin{pgfscope}%
\pgfsetbuttcap%
\pgfsetroundjoin%
\definecolor{currentfill}{rgb}{0.000000,0.000000,0.000000}%
\pgfsetfillcolor{currentfill}%
\pgfsetlinewidth{0.602250pt}%
\definecolor{currentstroke}{rgb}{0.000000,0.000000,0.000000}%
\pgfsetstrokecolor{currentstroke}%
\pgfsetdash{}{0pt}%
\pgfsys@defobject{currentmarker}{\pgfqpoint{-0.034722in}{0.000000in}}{\pgfqpoint{-0.000000in}{0.000000in}}{%
\pgfpathmoveto{\pgfqpoint{-0.000000in}{0.000000in}}%
\pgfpathlineto{\pgfqpoint{-0.034722in}{0.000000in}}%
\pgfusepath{stroke,fill}%
}%
\begin{pgfscope}%
\pgfsys@transformshift{0.630800in}{1.385561in}%
\pgfsys@useobject{currentmarker}{}%
\end{pgfscope}%
\end{pgfscope}%
\begin{pgfscope}%
\definecolor{textcolor}{rgb}{0.000000,0.000000,0.000000}%
\pgfsetstrokecolor{textcolor}%
\pgfsetfillcolor{textcolor}%
\pgftext[x=0.411773in, y=1.352238in, left, base]{\color{textcolor}{\sffamily\fontsize{7.000000}{8.400000}\selectfont\catcode`\^=\active\def^{\ifmmode\sp\else\^{}\fi}\catcode`\%=\active\def
\end{pgfscope}%
\begin{pgfscope}%
\pgfpathrectangle{\pgfqpoint{0.630800in}{0.648000in}}{\pgfqpoint{2.589600in}{1.512000in}}%
\pgfusepath{clip}%
\pgfsetrectcap%
\pgfsetroundjoin%
\pgfsetlinewidth{0.451687pt}%
\definecolor{currentstroke}{rgb}{0.898039,0.905882,0.921569}%
\pgfsetstrokecolor{currentstroke}%
\pgfsetdash{}{0pt}%
\pgfpathmoveto{\pgfqpoint{0.630800in}{1.754341in}}%
\pgfpathlineto{\pgfqpoint{3.220400in}{1.754341in}}%
\pgfusepath{stroke}%
\end{pgfscope}%
\begin{pgfscope}%
\pgfsetbuttcap%
\pgfsetroundjoin%
\definecolor{currentfill}{rgb}{0.000000,0.000000,0.000000}%
\pgfsetfillcolor{currentfill}%
\pgfsetlinewidth{0.602250pt}%
\definecolor{currentstroke}{rgb}{0.000000,0.000000,0.000000}%
\pgfsetstrokecolor{currentstroke}%
\pgfsetdash{}{0pt}%
\pgfsys@defobject{currentmarker}{\pgfqpoint{-0.034722in}{0.000000in}}{\pgfqpoint{-0.000000in}{0.000000in}}{%
\pgfpathmoveto{\pgfqpoint{-0.000000in}{0.000000in}}%
\pgfpathlineto{\pgfqpoint{-0.034722in}{0.000000in}}%
\pgfusepath{stroke,fill}%
}%
\begin{pgfscope}%
\pgfsys@transformshift{0.630800in}{1.754341in}%
\pgfsys@useobject{currentmarker}{}%
\end{pgfscope}%
\end{pgfscope}%
\begin{pgfscope}%
\definecolor{textcolor}{rgb}{0.000000,0.000000,0.000000}%
\pgfsetstrokecolor{textcolor}%
\pgfsetfillcolor{textcolor}%
\pgftext[x=0.411773in, y=1.721019in, left, base]{\color{textcolor}{\sffamily\fontsize{7.000000}{8.400000}\selectfont\catcode`\^=\active\def^{\ifmmode\sp\else\^{}\fi}\catcode`\%=\active\def
\end{pgfscope}%
\begin{pgfscope}%
\pgfpathrectangle{\pgfqpoint{0.630800in}{0.648000in}}{\pgfqpoint{2.589600in}{1.512000in}}%
\pgfusepath{clip}%
\pgfsetrectcap%
\pgfsetroundjoin%
\pgfsetlinewidth{0.451687pt}%
\definecolor{currentstroke}{rgb}{0.898039,0.905882,0.921569}%
\pgfsetstrokecolor{currentstroke}%
\pgfsetdash{}{0pt}%
\pgfpathmoveto{\pgfqpoint{0.630800in}{2.123122in}}%
\pgfpathlineto{\pgfqpoint{3.220400in}{2.123122in}}%
\pgfusepath{stroke}%
\end{pgfscope}%
\begin{pgfscope}%
\pgfsetbuttcap%
\pgfsetroundjoin%
\definecolor{currentfill}{rgb}{0.000000,0.000000,0.000000}%
\pgfsetfillcolor{currentfill}%
\pgfsetlinewidth{0.602250pt}%
\definecolor{currentstroke}{rgb}{0.000000,0.000000,0.000000}%
\pgfsetstrokecolor{currentstroke}%
\pgfsetdash{}{0pt}%
\pgfsys@defobject{currentmarker}{\pgfqpoint{-0.034722in}{0.000000in}}{\pgfqpoint{-0.000000in}{0.000000in}}{%
\pgfpathmoveto{\pgfqpoint{-0.000000in}{0.000000in}}%
\pgfpathlineto{\pgfqpoint{-0.034722in}{0.000000in}}%
\pgfusepath{stroke,fill}%
}%
\begin{pgfscope}%
\pgfsys@transformshift{0.630800in}{2.123122in}%
\pgfsys@useobject{currentmarker}{}%
\end{pgfscope}%
\end{pgfscope}%
\begin{pgfscope}%
\definecolor{textcolor}{rgb}{0.000000,0.000000,0.000000}%
\pgfsetstrokecolor{textcolor}%
\pgfsetfillcolor{textcolor}%
\pgftext[x=0.366564in, y=2.089799in, left, base]{\color{textcolor}{\sffamily\fontsize{7.000000}{8.400000}\selectfont\catcode`\^=\active\def^{\ifmmode\sp\else\^{}\fi}\catcode`\%=\active\def
\end{pgfscope}%
\begin{pgfscope}%
\definecolor{textcolor}{rgb}{0.000000,0.000000,0.000000}%
\pgfsetstrokecolor{textcolor}%
\pgfsetfillcolor{textcolor}%
\pgftext[x=0.324898in,y=1.404000in,,bottom,rotate=90.000000]{\color{textcolor}{\sffamily\fontsize{8.000000}{9.600000}\selectfont\catcode`\^=\active\def^{\ifmmode\sp\else\^{}\fi}\catcode`\%=\active\def
\end{pgfscope}%
\begin{pgfscope}%
\pgfpathrectangle{\pgfqpoint{0.630800in}{0.648000in}}{\pgfqpoint{2.589600in}{1.512000in}}%
\pgfusepath{clip}%
\pgfsetbuttcap%
\pgfsetroundjoin%
\pgfsetlinewidth{0.602250pt}%
\definecolor{currentstroke}{rgb}{0.611765,0.639216,0.686275}%
\pgfsetstrokecolor{currentstroke}%
\pgfsetdash{{2.220000pt}{0.960000pt}}{0.000000pt}%
\pgfpathmoveto{\pgfqpoint{1.228400in}{0.648000in}}%
\pgfpathlineto{\pgfqpoint{1.228400in}{2.160000in}}%
\pgfusepath{stroke}%
\end{pgfscope}%
\begin{pgfscope}%
\pgfpathrectangle{\pgfqpoint{0.630800in}{0.648000in}}{\pgfqpoint{2.589600in}{1.512000in}}%
\pgfusepath{clip}%
\pgfsetrectcap%
\pgfsetroundjoin%
\pgfsetlinewidth{1.204500pt}%
\definecolor{currentstroke}{rgb}{0.392157,0.454902,0.545098}%
\pgfsetstrokecolor{currentstroke}%
\pgfsetdash{}{0pt}%
\pgfpathmoveto{\pgfqpoint{0.630800in}{0.648000in}}%
\pgfpathlineto{\pgfqpoint{0.730400in}{0.648000in}}%
\pgfpathlineto{\pgfqpoint{0.730400in}{0.657336in}}%
\pgfpathlineto{\pgfqpoint{0.830000in}{0.657336in}}%
\pgfpathlineto{\pgfqpoint{0.830000in}{0.659670in}}%
\pgfpathlineto{\pgfqpoint{0.896400in}{0.659670in}}%
\pgfpathlineto{\pgfqpoint{0.896400in}{0.662004in}}%
\pgfpathlineto{\pgfqpoint{0.935459in}{0.662004in}}%
\pgfpathlineto{\pgfqpoint{0.935459in}{0.664338in}}%
\pgfpathlineto{\pgfqpoint{0.943829in}{0.664338in}}%
\pgfpathlineto{\pgfqpoint{0.943829in}{0.673675in}}%
\pgfpathlineto{\pgfqpoint{0.979400in}{0.673675in}}%
\pgfpathlineto{\pgfqpoint{0.979400in}{0.676009in}}%
\pgfpathlineto{\pgfqpoint{1.007067in}{0.676009in}}%
\pgfpathlineto{\pgfqpoint{1.007067in}{0.678343in}}%
\pgfpathlineto{\pgfqpoint{1.069801in}{0.678343in}}%
\pgfpathlineto{\pgfqpoint{1.069801in}{0.680677in}}%
\pgfpathlineto{\pgfqpoint{1.091021in}{0.680677in}}%
\pgfpathlineto{\pgfqpoint{1.091021in}{0.683011in}}%
\pgfpathlineto{\pgfqpoint{1.159710in}{0.683011in}}%
\pgfpathlineto{\pgfqpoint{1.159710in}{0.685345in}}%
\pgfpathlineto{\pgfqpoint{1.168036in}{0.685345in}}%
\pgfpathlineto{\pgfqpoint{1.168036in}{0.690013in}}%
\pgfpathlineto{\pgfqpoint{1.228400in}{0.690013in}}%
\pgfpathlineto{\pgfqpoint{1.228400in}{1.808025in}}%
\pgfpathlineto{\pgfqpoint{1.254439in}{1.808025in}}%
\pgfpathlineto{\pgfqpoint{1.254439in}{1.810359in}}%
\pgfpathlineto{\pgfqpoint{1.283733in}{1.810359in}}%
\pgfpathlineto{\pgfqpoint{1.283733in}{1.812693in}}%
\pgfpathlineto{\pgfqpoint{1.286988in}{1.812693in}}%
\pgfpathlineto{\pgfqpoint{1.286988in}{1.815027in}}%
\pgfpathlineto{\pgfqpoint{1.350359in}{1.815027in}}%
\pgfpathlineto{\pgfqpoint{1.350359in}{1.817361in}}%
\pgfpathlineto{\pgfqpoint{1.364218in}{1.817361in}}%
\pgfpathlineto{\pgfqpoint{1.364218in}{1.819695in}}%
\pgfpathlineto{\pgfqpoint{1.425214in}{1.819695in}}%
\pgfpathlineto{\pgfqpoint{1.425214in}{1.824363in}}%
\pgfpathlineto{\pgfqpoint{1.427600in}{1.824363in}}%
\pgfpathlineto{\pgfqpoint{1.427600in}{1.829031in}}%
\pgfpathlineto{\pgfqpoint{1.449733in}{1.829031in}}%
\pgfpathlineto{\pgfqpoint{1.449733in}{1.831365in}}%
\pgfpathlineto{\pgfqpoint{1.494000in}{1.831365in}}%
\pgfpathlineto{\pgfqpoint{1.494000in}{1.833699in}}%
\pgfpathlineto{\pgfqpoint{1.529079in}{1.833699in}}%
\pgfpathlineto{\pgfqpoint{1.529079in}{1.836033in}}%
\pgfpathlineto{\pgfqpoint{1.535438in}{1.836033in}}%
\pgfpathlineto{\pgfqpoint{1.535438in}{1.838367in}}%
\pgfpathlineto{\pgfqpoint{1.601900in}{1.838367in}}%
\pgfpathlineto{\pgfqpoint{1.601900in}{1.840701in}}%
\pgfpathlineto{\pgfqpoint{1.612333in}{1.840701in}}%
\pgfpathlineto{\pgfqpoint{1.612333in}{1.845370in}}%
\pgfpathlineto{\pgfqpoint{1.675756in}{1.845370in}}%
\pgfpathlineto{\pgfqpoint{1.675756in}{1.850038in}}%
\pgfpathlineto{\pgfqpoint{1.682273in}{1.850038in}}%
\pgfpathlineto{\pgfqpoint{1.682273in}{1.854706in}}%
\pgfpathlineto{\pgfqpoint{1.697106in}{1.854706in}}%
\pgfpathlineto{\pgfqpoint{1.697106in}{1.857040in}}%
\pgfpathlineto{\pgfqpoint{1.705650in}{1.857040in}}%
\pgfpathlineto{\pgfqpoint{1.706690in}{1.866376in}}%
\pgfpathlineto{\pgfqpoint{1.721266in}{1.866376in}}%
\pgfpathlineto{\pgfqpoint{1.721266in}{1.871044in}}%
\pgfpathlineto{\pgfqpoint{1.820616in}{1.871044in}}%
\pgfpathlineto{\pgfqpoint{1.820616in}{1.875712in}}%
\pgfpathlineto{\pgfqpoint{1.826000in}{1.875712in}}%
\pgfpathlineto{\pgfqpoint{1.826000in}{1.878046in}}%
\pgfpathlineto{\pgfqpoint{1.892400in}{1.878046in}}%
\pgfpathlineto{\pgfqpoint{1.892400in}{1.882714in}}%
\pgfpathlineto{\pgfqpoint{1.895647in}{1.882714in}}%
\pgfpathlineto{\pgfqpoint{1.895647in}{1.885048in}}%
\pgfpathlineto{\pgfqpoint{1.902165in}{1.885048in}}%
\pgfpathlineto{\pgfqpoint{1.902165in}{1.887383in}}%
\pgfpathlineto{\pgfqpoint{1.931459in}{1.887383in}}%
\pgfpathlineto{\pgfqpoint{1.931459in}{1.892051in}}%
\pgfpathlineto{\pgfqpoint{1.944821in}{1.892051in}}%
\pgfpathlineto{\pgfqpoint{1.944821in}{1.894385in}}%
\pgfpathlineto{\pgfqpoint{1.952764in}{1.894385in}}%
\pgfpathlineto{\pgfqpoint{1.952764in}{1.896719in}}%
\pgfpathlineto{\pgfqpoint{1.987257in}{1.896719in}}%
\pgfpathlineto{\pgfqpoint{1.987257in}{1.899053in}}%
\pgfpathlineto{\pgfqpoint{1.998787in}{1.899053in}}%
\pgfpathlineto{\pgfqpoint{1.998787in}{1.901387in}}%
\pgfpathlineto{\pgfqpoint{2.025200in}{1.901387in}}%
\pgfpathlineto{\pgfqpoint{2.025200in}{1.906055in}}%
\pgfpathlineto{\pgfqpoint{2.067137in}{1.906055in}}%
\pgfpathlineto{\pgfqpoint{2.067137in}{1.908389in}}%
\pgfpathlineto{\pgfqpoint{2.090149in}{1.908389in}}%
\pgfpathlineto{\pgfqpoint{2.090149in}{1.910723in}}%
\pgfpathlineto{\pgfqpoint{2.133855in}{1.910723in}}%
\pgfpathlineto{\pgfqpoint{2.133855in}{1.920059in}}%
\pgfpathlineto{\pgfqpoint{2.150870in}{1.920059in}}%
\pgfpathlineto{\pgfqpoint{2.150870in}{1.948068in}}%
\pgfpathlineto{\pgfqpoint{2.165812in}{1.948068in}}%
\pgfpathlineto{\pgfqpoint{2.165812in}{1.950402in}}%
\pgfpathlineto{\pgfqpoint{2.184560in}{1.950402in}}%
\pgfpathlineto{\pgfqpoint{2.184560in}{1.952736in}}%
\pgfpathlineto{\pgfqpoint{2.187050in}{1.952736in}}%
\pgfpathlineto{\pgfqpoint{2.187050in}{1.955070in}}%
\pgfpathlineto{\pgfqpoint{2.191851in}{1.955070in}}%
\pgfpathlineto{\pgfqpoint{2.191851in}{1.964406in}}%
\pgfpathlineto{\pgfqpoint{2.200798in}{1.964406in}}%
\pgfpathlineto{\pgfqpoint{2.200798in}{1.966740in}}%
\pgfpathlineto{\pgfqpoint{2.216557in}{1.966740in}}%
\pgfpathlineto{\pgfqpoint{2.216557in}{1.969074in}}%
\pgfpathlineto{\pgfqpoint{2.218136in}{1.969074in}}%
\pgfpathlineto{\pgfqpoint{2.218136in}{1.971408in}}%
\pgfpathlineto{\pgfqpoint{2.224400in}{1.971408in}}%
\pgfpathlineto{\pgfqpoint{2.224400in}{1.976077in}}%
\pgfpathlineto{\pgfqpoint{2.230996in}{1.976077in}}%
\pgfpathlineto{\pgfqpoint{2.231889in}{1.980745in}}%
\pgfpathlineto{\pgfqpoint{2.232564in}{1.980745in}}%
\pgfpathlineto{\pgfqpoint{2.232564in}{1.990081in}}%
\pgfpathlineto{\pgfqpoint{2.246290in}{1.990081in}}%
\pgfpathlineto{\pgfqpoint{2.246290in}{1.992415in}}%
\pgfpathlineto{\pgfqpoint{2.250611in}{1.992415in}}%
\pgfpathlineto{\pgfqpoint{2.250611in}{1.994749in}}%
\pgfpathlineto{\pgfqpoint{2.256019in}{1.994749in}}%
\pgfpathlineto{\pgfqpoint{2.256019in}{1.997083in}}%
\pgfpathlineto{\pgfqpoint{2.257235in}{1.997083in}}%
\pgfpathlineto{\pgfqpoint{2.257235in}{2.001751in}}%
\pgfpathlineto{\pgfqpoint{2.262919in}{2.001751in}}%
\pgfpathlineto{\pgfqpoint{2.263005in}{2.006419in}}%
\pgfpathlineto{\pgfqpoint{2.264240in}{2.006419in}}%
\pgfpathlineto{\pgfqpoint{2.264240in}{2.011087in}}%
\pgfpathlineto{\pgfqpoint{2.276140in}{2.011087in}}%
\pgfpathlineto{\pgfqpoint{2.276140in}{2.013421in}}%
\pgfpathlineto{\pgfqpoint{2.282988in}{2.013421in}}%
\pgfpathlineto{\pgfqpoint{2.282988in}{2.018090in}}%
\pgfpathlineto{\pgfqpoint{2.288658in}{2.018090in}}%
\pgfpathlineto{\pgfqpoint{2.288658in}{2.020424in}}%
\pgfpathlineto{\pgfqpoint{2.297564in}{2.020424in}}%
\pgfpathlineto{\pgfqpoint{2.297564in}{2.022758in}}%
\pgfpathlineto{\pgfqpoint{2.306039in}{2.022758in}}%
\pgfpathlineto{\pgfqpoint{2.306424in}{2.027426in}}%
\pgfpathlineto{\pgfqpoint{2.310747in}{2.027426in}}%
\pgfpathlineto{\pgfqpoint{2.310747in}{2.032094in}}%
\pgfpathlineto{\pgfqpoint{2.318992in}{2.032094in}}%
\pgfpathlineto{\pgfqpoint{2.318992in}{2.034428in}}%
\pgfpathlineto{\pgfqpoint{2.326264in}{2.034428in}}%
\pgfpathlineto{\pgfqpoint{2.326264in}{2.036762in}}%
\pgfpathlineto{\pgfqpoint{2.330357in}{2.036762in}}%
\pgfpathlineto{\pgfqpoint{2.331315in}{2.043764in}}%
\pgfpathlineto{\pgfqpoint{2.332875in}{2.043764in}}%
\pgfpathlineto{\pgfqpoint{2.332875in}{2.046098in}}%
\pgfpathlineto{\pgfqpoint{2.345302in}{2.046098in}}%
\pgfpathlineto{\pgfqpoint{2.345302in}{2.050766in}}%
\pgfpathlineto{\pgfqpoint{2.347363in}{2.050766in}}%
\pgfpathlineto{\pgfqpoint{2.347363in}{2.053100in}}%
\pgfpathlineto{\pgfqpoint{2.352092in}{2.053100in}}%
\pgfpathlineto{\pgfqpoint{2.352092in}{2.055434in}}%
\pgfpathlineto{\pgfqpoint{2.360695in}{2.055434in}}%
\pgfpathlineto{\pgfqpoint{2.360695in}{2.067105in}}%
\pgfpathlineto{\pgfqpoint{2.370060in}{2.067105in}}%
\pgfpathlineto{\pgfqpoint{2.370060in}{2.069439in}}%
\pgfpathlineto{\pgfqpoint{2.373057in}{2.069439in}}%
\pgfpathlineto{\pgfqpoint{2.373057in}{2.071773in}}%
\pgfpathlineto{\pgfqpoint{2.387382in}{2.071773in}}%
\pgfpathlineto{\pgfqpoint{2.387382in}{2.076441in}}%
\pgfpathlineto{\pgfqpoint{2.397040in}{2.076441in}}%
\pgfpathlineto{\pgfqpoint{2.397040in}{2.078775in}}%
\pgfpathlineto{\pgfqpoint{2.400165in}{2.078775in}}%
\pgfpathlineto{\pgfqpoint{2.400165in}{2.081109in}}%
\pgfpathlineto{\pgfqpoint{2.414114in}{2.081109in}}%
\pgfpathlineto{\pgfqpoint{2.414114in}{2.085777in}}%
\pgfpathlineto{\pgfqpoint{2.416809in}{2.085777in}}%
\pgfpathlineto{\pgfqpoint{2.416809in}{2.088111in}}%
\pgfpathlineto{\pgfqpoint{2.483030in}{2.088111in}}%
\pgfpathlineto{\pgfqpoint{2.483030in}{2.090445in}}%
\pgfpathlineto{\pgfqpoint{2.543199in}{2.090445in}}%
\pgfpathlineto{\pgfqpoint{2.543199in}{2.092779in}}%
\pgfpathlineto{\pgfqpoint{2.556400in}{2.092779in}}%
\pgfpathlineto{\pgfqpoint{2.556400in}{2.095113in}}%
\pgfpathlineto{\pgfqpoint{2.593034in}{2.095113in}}%
\pgfpathlineto{\pgfqpoint{2.593703in}{2.099781in}}%
\pgfpathlineto{\pgfqpoint{2.624662in}{2.099781in}}%
\pgfpathlineto{\pgfqpoint{2.624662in}{2.102115in}}%
\pgfpathlineto{\pgfqpoint{2.637376in}{2.102115in}}%
\pgfpathlineto{\pgfqpoint{2.637376in}{2.104450in}}%
\pgfpathlineto{\pgfqpoint{2.702105in}{2.104450in}}%
\pgfpathlineto{\pgfqpoint{2.702105in}{2.106784in}}%
\pgfpathlineto{\pgfqpoint{2.732105in}{2.106784in}}%
\pgfpathlineto{\pgfqpoint{2.732105in}{2.109118in}}%
\pgfpathlineto{\pgfqpoint{2.744469in}{2.109118in}}%
\pgfpathlineto{\pgfqpoint{2.744469in}{2.113786in}}%
\pgfpathlineto{\pgfqpoint{2.859167in}{2.113786in}}%
\pgfpathlineto{\pgfqpoint{2.859167in}{2.116120in}}%
\pgfpathlineto{\pgfqpoint{2.920894in}{2.116120in}}%
\pgfpathlineto{\pgfqpoint{2.922003in}{2.120788in}}%
\pgfpathlineto{\pgfqpoint{2.939371in}{2.120788in}}%
\pgfpathlineto{\pgfqpoint{2.939371in}{2.123122in}}%
\pgfpathlineto{\pgfqpoint{3.220400in}{2.123122in}}%
\pgfpathlineto{\pgfqpoint{3.220400in}{2.123122in}}%
\pgfusepath{stroke}%
\end{pgfscope}%
\begin{pgfscope}%
\pgfpathrectangle{\pgfqpoint{0.630800in}{0.648000in}}{\pgfqpoint{2.589600in}{1.512000in}}%
\pgfusepath{clip}%
\pgfsetbuttcap%
\pgfsetroundjoin%
\pgfsetlinewidth{1.204500pt}%
\definecolor{currentstroke}{rgb}{0.000000,0.447059,0.698039}%
\pgfsetstrokecolor{currentstroke}%
\pgfsetdash{{4.440000pt}{1.920000pt}}{0.000000pt}%
\pgfpathmoveto{\pgfqpoint{0.630800in}{0.648000in}}%
\pgfpathlineto{\pgfqpoint{0.935459in}{0.648000in}}%
\pgfpathlineto{\pgfqpoint{0.935459in}{0.663366in}}%
\pgfpathlineto{\pgfqpoint{1.069801in}{0.663366in}}%
\pgfpathlineto{\pgfqpoint{1.069801in}{0.678732in}}%
\pgfpathlineto{\pgfqpoint{1.425214in}{0.678732in}}%
\pgfpathlineto{\pgfqpoint{1.425214in}{0.709463in}}%
\pgfpathlineto{\pgfqpoint{1.529079in}{0.709463in}}%
\pgfpathlineto{\pgfqpoint{1.529079in}{0.724829in}}%
\pgfpathlineto{\pgfqpoint{1.535438in}{0.724829in}}%
\pgfpathlineto{\pgfqpoint{1.535438in}{0.740195in}}%
\pgfpathlineto{\pgfqpoint{1.612333in}{0.740195in}}%
\pgfpathlineto{\pgfqpoint{1.612333in}{0.770927in}}%
\pgfpathlineto{\pgfqpoint{1.675756in}{0.770927in}}%
\pgfpathlineto{\pgfqpoint{1.675756in}{0.801659in}}%
\pgfpathlineto{\pgfqpoint{1.682273in}{0.801659in}}%
\pgfpathlineto{\pgfqpoint{1.682273in}{0.832390in}}%
\pgfpathlineto{\pgfqpoint{1.705650in}{0.832390in}}%
\pgfpathlineto{\pgfqpoint{1.706690in}{0.893854in}}%
\pgfpathlineto{\pgfqpoint{1.721266in}{0.893854in}}%
\pgfpathlineto{\pgfqpoint{1.721266in}{0.924585in}}%
\pgfpathlineto{\pgfqpoint{1.892400in}{0.924585in}}%
\pgfpathlineto{\pgfqpoint{1.892400in}{0.939951in}}%
\pgfpathlineto{\pgfqpoint{1.895647in}{0.939951in}}%
\pgfpathlineto{\pgfqpoint{1.895647in}{0.955317in}}%
\pgfpathlineto{\pgfqpoint{1.902165in}{0.955317in}}%
\pgfpathlineto{\pgfqpoint{1.902165in}{0.970683in}}%
\pgfpathlineto{\pgfqpoint{1.931459in}{0.970683in}}%
\pgfpathlineto{\pgfqpoint{1.931459in}{1.001415in}}%
\pgfpathlineto{\pgfqpoint{1.944821in}{1.001415in}}%
\pgfpathlineto{\pgfqpoint{1.944821in}{1.016780in}}%
\pgfpathlineto{\pgfqpoint{1.998787in}{1.016780in}}%
\pgfpathlineto{\pgfqpoint{1.998787in}{1.032146in}}%
\pgfpathlineto{\pgfqpoint{2.025200in}{1.032146in}}%
\pgfpathlineto{\pgfqpoint{2.025200in}{1.062878in}}%
\pgfpathlineto{\pgfqpoint{2.133855in}{1.062878in}}%
\pgfpathlineto{\pgfqpoint{2.133855in}{1.124341in}}%
\pgfpathlineto{\pgfqpoint{2.150870in}{1.124341in}}%
\pgfpathlineto{\pgfqpoint{2.150870in}{1.308732in}}%
\pgfpathlineto{\pgfqpoint{2.165812in}{1.308732in}}%
\pgfpathlineto{\pgfqpoint{2.165812in}{1.324098in}}%
\pgfpathlineto{\pgfqpoint{2.187050in}{1.324098in}}%
\pgfpathlineto{\pgfqpoint{2.187050in}{1.339463in}}%
\pgfpathlineto{\pgfqpoint{2.191851in}{1.339463in}}%
\pgfpathlineto{\pgfqpoint{2.191851in}{1.400927in}}%
\pgfpathlineto{\pgfqpoint{2.200798in}{1.400927in}}%
\pgfpathlineto{\pgfqpoint{2.200798in}{1.416293in}}%
\pgfpathlineto{\pgfqpoint{2.216557in}{1.416293in}}%
\pgfpathlineto{\pgfqpoint{2.216557in}{1.431659in}}%
\pgfpathlineto{\pgfqpoint{2.218136in}{1.431659in}}%
\pgfpathlineto{\pgfqpoint{2.218136in}{1.447024in}}%
\pgfpathlineto{\pgfqpoint{2.230996in}{1.447024in}}%
\pgfpathlineto{\pgfqpoint{2.231889in}{1.477756in}}%
\pgfpathlineto{\pgfqpoint{2.232564in}{1.477756in}}%
\pgfpathlineto{\pgfqpoint{2.232564in}{1.539220in}}%
\pgfpathlineto{\pgfqpoint{2.246290in}{1.539220in}}%
\pgfpathlineto{\pgfqpoint{2.246290in}{1.554585in}}%
\pgfpathlineto{\pgfqpoint{2.250611in}{1.554585in}}%
\pgfpathlineto{\pgfqpoint{2.250611in}{1.569951in}}%
\pgfpathlineto{\pgfqpoint{2.256019in}{1.569951in}}%
\pgfpathlineto{\pgfqpoint{2.256019in}{1.585317in}}%
\pgfpathlineto{\pgfqpoint{2.257235in}{1.585317in}}%
\pgfpathlineto{\pgfqpoint{2.257235in}{1.616049in}}%
\pgfpathlineto{\pgfqpoint{2.262919in}{1.616049in}}%
\pgfpathlineto{\pgfqpoint{2.263005in}{1.646780in}}%
\pgfpathlineto{\pgfqpoint{2.264240in}{1.646780in}}%
\pgfpathlineto{\pgfqpoint{2.264240in}{1.662146in}}%
\pgfpathlineto{\pgfqpoint{2.276140in}{1.662146in}}%
\pgfpathlineto{\pgfqpoint{2.276140in}{1.677512in}}%
\pgfpathlineto{\pgfqpoint{2.282988in}{1.677512in}}%
\pgfpathlineto{\pgfqpoint{2.282988in}{1.708244in}}%
\pgfpathlineto{\pgfqpoint{2.288658in}{1.708244in}}%
\pgfpathlineto{\pgfqpoint{2.288658in}{1.723610in}}%
\pgfpathlineto{\pgfqpoint{2.306039in}{1.723610in}}%
\pgfpathlineto{\pgfqpoint{2.306424in}{1.754341in}}%
\pgfpathlineto{\pgfqpoint{2.318992in}{1.754341in}}%
\pgfpathlineto{\pgfqpoint{2.318992in}{1.769707in}}%
\pgfpathlineto{\pgfqpoint{2.326264in}{1.769707in}}%
\pgfpathlineto{\pgfqpoint{2.326264in}{1.785073in}}%
\pgfpathlineto{\pgfqpoint{2.330357in}{1.785073in}}%
\pgfpathlineto{\pgfqpoint{2.331315in}{1.831171in}}%
\pgfpathlineto{\pgfqpoint{2.332875in}{1.831171in}}%
\pgfpathlineto{\pgfqpoint{2.332875in}{1.846537in}}%
\pgfpathlineto{\pgfqpoint{2.345302in}{1.846537in}}%
\pgfpathlineto{\pgfqpoint{2.345302in}{1.877268in}}%
\pgfpathlineto{\pgfqpoint{2.347363in}{1.877268in}}%
\pgfpathlineto{\pgfqpoint{2.347363in}{1.892634in}}%
\pgfpathlineto{\pgfqpoint{2.352092in}{1.892634in}}%
\pgfpathlineto{\pgfqpoint{2.352092in}{1.908000in}}%
\pgfpathlineto{\pgfqpoint{2.360695in}{1.908000in}}%
\pgfpathlineto{\pgfqpoint{2.360695in}{1.984829in}}%
\pgfpathlineto{\pgfqpoint{2.370060in}{1.984829in}}%
\pgfpathlineto{\pgfqpoint{2.370060in}{2.000195in}}%
\pgfpathlineto{\pgfqpoint{2.373057in}{2.000195in}}%
\pgfpathlineto{\pgfqpoint{2.373057in}{2.015561in}}%
\pgfpathlineto{\pgfqpoint{2.397040in}{2.015561in}}%
\pgfpathlineto{\pgfqpoint{2.397040in}{2.030927in}}%
\pgfpathlineto{\pgfqpoint{2.400165in}{2.030927in}}%
\pgfpathlineto{\pgfqpoint{2.400165in}{2.046293in}}%
\pgfpathlineto{\pgfqpoint{2.414114in}{2.046293in}}%
\pgfpathlineto{\pgfqpoint{2.414114in}{2.077024in}}%
\pgfpathlineto{\pgfqpoint{2.416809in}{2.077024in}}%
\pgfpathlineto{\pgfqpoint{2.416809in}{2.092390in}}%
\pgfpathlineto{\pgfqpoint{2.483030in}{2.092390in}}%
\pgfpathlineto{\pgfqpoint{2.483030in}{2.107756in}}%
\pgfpathlineto{\pgfqpoint{2.593703in}{2.107756in}}%
\pgfpathlineto{\pgfqpoint{2.593703in}{2.123122in}}%
\pgfpathlineto{\pgfqpoint{3.220400in}{2.123122in}}%
\pgfpathlineto{\pgfqpoint{3.220400in}{2.123122in}}%
\pgfusepath{stroke}%
\end{pgfscope}%
\begin{pgfscope}%
\pgfpathrectangle{\pgfqpoint{0.630800in}{0.648000in}}{\pgfqpoint{2.589600in}{1.512000in}}%
\pgfusepath{clip}%
\pgfsetbuttcap%
\pgfsetroundjoin%
\pgfsetlinewidth{1.204500pt}%
\definecolor{currentstroke}{rgb}{0.000000,0.619608,0.450980}%
\pgfsetstrokecolor{currentstroke}%
\pgfsetdash{{7.680000pt}{1.920000pt}{1.200000pt}{1.920000pt}}{0.000000pt}%
\pgfpathmoveto{\pgfqpoint{0.630800in}{0.648000in}}%
\pgfpathlineto{\pgfqpoint{2.090149in}{0.648000in}}%
\pgfpathlineto{\pgfqpoint{2.090149in}{0.746341in}}%
\pgfpathlineto{\pgfqpoint{2.297564in}{0.746341in}}%
\pgfpathlineto{\pgfqpoint{2.297564in}{0.844683in}}%
\pgfpathlineto{\pgfqpoint{2.310747in}{0.844683in}}%
\pgfpathlineto{\pgfqpoint{2.310747in}{0.943024in}}%
\pgfpathlineto{\pgfqpoint{2.310747in}{0.943024in}}%
\pgfpathlineto{\pgfqpoint{2.310747in}{1.041366in}}%
\pgfpathlineto{\pgfqpoint{2.543199in}{1.041366in}}%
\pgfpathlineto{\pgfqpoint{2.543199in}{1.139707in}}%
\pgfpathlineto{\pgfqpoint{2.556400in}{1.139707in}}%
\pgfpathlineto{\pgfqpoint{2.556400in}{1.238049in}}%
\pgfpathlineto{\pgfqpoint{2.593034in}{1.238049in}}%
\pgfpathlineto{\pgfqpoint{2.593034in}{1.336390in}}%
\pgfpathlineto{\pgfqpoint{2.702105in}{1.336390in}}%
\pgfpathlineto{\pgfqpoint{2.702105in}{1.434732in}}%
\pgfpathlineto{\pgfqpoint{2.732105in}{1.434732in}}%
\pgfpathlineto{\pgfqpoint{2.732105in}{1.533073in}}%
\pgfpathlineto{\pgfqpoint{2.744469in}{1.533073in}}%
\pgfpathlineto{\pgfqpoint{2.744469in}{1.631415in}}%
\pgfpathlineto{\pgfqpoint{2.744469in}{1.631415in}}%
\pgfpathlineto{\pgfqpoint{2.744469in}{1.729756in}}%
\pgfpathlineto{\pgfqpoint{2.859167in}{1.729756in}}%
\pgfpathlineto{\pgfqpoint{2.859167in}{1.828098in}}%
\pgfpathlineto{\pgfqpoint{2.920894in}{1.828098in}}%
\pgfpathlineto{\pgfqpoint{2.920894in}{1.926439in}}%
\pgfpathlineto{\pgfqpoint{2.922003in}{1.926439in}}%
\pgfpathlineto{\pgfqpoint{2.922003in}{2.024780in}}%
\pgfpathlineto{\pgfqpoint{2.939371in}{2.024780in}}%
\pgfpathlineto{\pgfqpoint{2.939371in}{2.123122in}}%
\pgfpathlineto{\pgfqpoint{3.220400in}{2.123122in}}%
\pgfpathlineto{\pgfqpoint{3.220400in}{2.123122in}}%
\pgfusepath{stroke}%
\end{pgfscope}%
\begin{pgfscope}%
\pgfsetrectcap%
\pgfsetmiterjoin%
\pgfsetlinewidth{0.803000pt}%
\definecolor{currentstroke}{rgb}{0.000000,0.000000,0.000000}%
\pgfsetstrokecolor{currentstroke}%
\pgfsetdash{}{0pt}%
\pgfpathmoveto{\pgfqpoint{0.630800in}{0.648000in}}%
\pgfpathlineto{\pgfqpoint{0.630800in}{2.160000in}}%
\pgfusepath{stroke}%
\end{pgfscope}%
\begin{pgfscope}%
\pgfsetrectcap%
\pgfsetmiterjoin%
\pgfsetlinewidth{0.803000pt}%
\definecolor{currentstroke}{rgb}{0.000000,0.000000,0.000000}%
\pgfsetstrokecolor{currentstroke}%
\pgfsetdash{}{0pt}%
\pgfpathmoveto{\pgfqpoint{0.630800in}{0.648000in}}%
\pgfpathlineto{\pgfqpoint{3.220400in}{0.648000in}}%
\pgfusepath{stroke}%
\end{pgfscope}%
\begin{pgfscope}%
\definecolor{textcolor}{rgb}{0.000000,0.000000,0.000000}%
\pgfsetstrokecolor{textcolor}%
\pgfsetfillcolor{textcolor}%
\pgftext[x=1.925600in,y=2.215556in,,base]{\color{textcolor}{\sffamily\fontsize{7.000000}{8.400000}\selectfont\catcode`\^=\active\def^{\ifmmode\sp\else\^{}\fi}\catcode`\%=\active\def
\end{pgfscope}%
\begin{pgfscope}%
\pgfsetrectcap%
\pgfsetroundjoin%
\pgfsetlinewidth{1.204500pt}%
\definecolor{currentstroke}{rgb}{0.392157,0.454902,0.545098}%
\pgfsetstrokecolor{currentstroke}%
\pgfsetdash{}{0pt}%
\pgfpathmoveto{\pgfqpoint{0.387152in}{0.228075in}}%
\pgfpathlineto{\pgfqpoint{0.473263in}{0.228075in}}%
\pgfpathlineto{\pgfqpoint{0.473263in}{0.228075in}}%
\pgfpathlineto{\pgfqpoint{0.559375in}{0.228075in}}%
\pgfpathlineto{\pgfqpoint{0.559375in}{0.228075in}}%
\pgfusepath{stroke}%
\end{pgfscope}%
\begin{pgfscope}%
\definecolor{textcolor}{rgb}{0.000000,0.000000,0.000000}%
\pgfsetstrokecolor{textcolor}%
\pgfsetfillcolor{textcolor}%
\pgftext[x=0.602430in,y=0.197936in,left,base]{\color{textcolor}{\sffamily\fontsize{6.200000}{7.440000}\selectfont\catcode`\^=\active\def^{\ifmmode\sp\else\^{}\fi}\catcode`\%=\active\def
\end{pgfscope}%
\begin{pgfscope}%
\pgfsetbuttcap%
\pgfsetroundjoin%
\pgfsetlinewidth{1.204500pt}%
\definecolor{currentstroke}{rgb}{0.000000,0.447059,0.698039}%
\pgfsetstrokecolor{currentstroke}%
\pgfsetdash{{4.440000pt}{1.920000pt}}{0.000000pt}%
\pgfpathmoveto{\pgfqpoint{0.387152in}{0.103515in}}%
\pgfpathlineto{\pgfqpoint{0.473263in}{0.103515in}}%
\pgfpathlineto{\pgfqpoint{0.473263in}{0.103515in}}%
\pgfpathlineto{\pgfqpoint{0.559375in}{0.103515in}}%
\pgfpathlineto{\pgfqpoint{0.559375in}{0.103515in}}%
\pgfusepath{stroke}%
\end{pgfscope}%
\begin{pgfscope}%
\definecolor{textcolor}{rgb}{0.000000,0.000000,0.000000}%
\pgfsetstrokecolor{textcolor}%
\pgfsetfillcolor{textcolor}%
\pgftext[x=0.602430in,y=0.073376in,left,base]{\color{textcolor}{\sffamily\fontsize{6.200000}{7.440000}\selectfont\catcode`\^=\active\def^{\ifmmode\sp\else\^{}\fi}\catcode`\%=\active\def
\end{pgfscope}%
\begin{pgfscope}%
\pgfsetbuttcap%
\pgfsetroundjoin%
\pgfsetlinewidth{1.204500pt}%
\definecolor{currentstroke}{rgb}{0.000000,0.619608,0.450980}%
\pgfsetstrokecolor{currentstroke}%
\pgfsetdash{{7.680000pt}{1.920000pt}{1.200000pt}{1.920000pt}}{0.000000pt}%
\pgfpathmoveto{\pgfqpoint{1.736079in}{0.228075in}}%
\pgfpathlineto{\pgfqpoint{1.822190in}{0.228075in}}%
\pgfpathlineto{\pgfqpoint{1.822190in}{0.228075in}}%
\pgfpathlineto{\pgfqpoint{1.908301in}{0.228075in}}%
\pgfpathlineto{\pgfqpoint{1.908301in}{0.228075in}}%
\pgfusepath{stroke}%
\end{pgfscope}%
\begin{pgfscope}%
\definecolor{textcolor}{rgb}{0.000000,0.000000,0.000000}%
\pgfsetstrokecolor{textcolor}%
\pgfsetfillcolor{textcolor}%
\pgftext[x=1.951357in,y=0.197936in,left,base]{\color{textcolor}{\sffamily\fontsize{6.200000}{7.440000}\selectfont\catcode`\^=\active\def^{\ifmmode\sp\else\^{}\fi}\catcode`\%=\active\def
\end{pgfscope}%
\end{pgfpicture}%
\makeatother%
\endgroup%

%% file: sections/06-related-work.tex
\section{From Division Conventions to Their Algebra}
\label{sec:related}

In 1976, Meertens identified a coherence problem in ALGOL 68: its
\texttt{OVER} and \texttt{MOD} did not always reconstruct the dividend when
paired. He defined the remainder from the chosen quotient and proposed
returning the pair together~\cite{meertens1976_integral_division}.
Reconstruction still leaves the choice of rounding open. When exact division
is nonintegral, floor and ceiling select different coherent pairs even for
positive operands. In 1981, Spice Lisp made that choice explicit in its
interface, with division operations returning pairs that satisfy the same
reconstruction law~\cite{steele_fahlman1981_spice_lisp}.

The alternatives then acquired a common language. Boute organized
quotient-first and remainder-first definitions and compared truncating,
floor, and Euclidean division~\cite{boute1992}. Leijen captured the
quotient-first family in two equations, $q=f(D\exactdiv d)$ and $r=D-dq$,
where $f$ is the chosen rounding function~\cite{leijen2001_divmod}. Bantchev
broadened the scheme through an abstract integer
approximation~\cite{bantchev2006_divmod}. With the conventions expressed as
one family, the next question is algebraic: which transformations survive the
choice of rounding?

The algebra developed along several paths. \emph{Concrete Mathematics} records
nested floor and ceiling identities~\cite{concrete_math_1994}; compiler
strength reduction treats positive affine indices~\cite{amarasinghe1999}; and
Euclidean affine functions supply identities for calendar
algorithms~\cite{neri_schneider2023}. Coq mechanizes laws for Euclidean,
floor, and truncating division~\cite{coq8132_intdiv}. Existing results remain
fragmented across division conventions, law families, and application
settings. We give a systematic treatment of signed quotient and remainder
across all four conventions, unifying the laws and extending the algebra with
new exact characterizations.

As algebraic identities become compiler rewrites, automated methods help
check their correctness and discover transformations. Alive verifies LLVM
peephole optimizations~\cite{lopes2015_alive}, and Alive2 provides translation
validation for LLVM~\cite{lopes2021_alive2}. Alive-Infer infers rewrite
preconditions~\cite{menendez2017_alive_infer}; Souper synthesizes
optimizations~\cite{sasnauskas2017_souper}; and Hydra generalizes concrete
optimizations into reusable rewrites~\cite{hydra2024_generalization}.
Halide combines verification and synthesis to check and improve its
term-rewriting system~\cite{newcomb2020_halide}.

These methods automate the discovery, validation, and generalization of
transformations. The catalogue relates the integer-division laws from which
those transformations are built. Its classification of truncating
remainders explains the conditions of several addition laws. The
common-factor results show that a remainder scaling law and a cancellation
rule are two formulations of the same identity. They also relate division
by an exact quotient to quotient cancellation.
These connections organize laws across rounding conventions while keeping
exact mathematical conditions distinct from simpler tests that a compiler
can establish. The supplementary Appendix~A details the corresponding
results in prior mathematical and compiler work.

\FloatBarrier
\label{paper:last-main-page}

%% file: appendices.tex
\ifdefined\IncludeRelatedWorkAppendix
  \clearpage
  \appendix
  \begingroup
    \raggedbottom
    \input{appendices/related-work}

    \par
  \endgroup
\fi
\ifdefined\IncludeArtifactAppendix
  \ifdefined\IncludeRelatedWorkAppendix\else
    \appendix
  \fi
  \clearpage
  \input{appendices/artifact}
\fi

%% file: appendices/related-work.tex
\section{Connections to Prior Work}
\label{app:related-work}

This paper unifies the algebra of signed integer quotient and remainder
around the properties of unrounded rational division. Earlier results remain
spread across division conventions, law families, and application settings.
The catalogue brings these results together by following what becomes of
familiar rational identities under Euclidean, truncating, floor, and ceiling
division. Some identities survive rounding unchanged, while others need
conditions or replacement formulas. The discreteness of integers introduces
further properties. Quotient and remainder laws are developed together, with
the range and sign of the remainder explaining when a quotient identity holds.
These connections show how several laws follow from the same constraints on
remainders, and how differently stated results can be equivalent.

This treatment also yields new exact characterizations for truncating
division. Theorem~2.4 classifies when congruent inputs have equal or different
remainders, and Theorem~2.5 characterizes quotient additivity.
Theorems~2.6 and~2.8 replace earlier sufficient conditions for the exact-addend
and remainder-of-a-sum laws with necessary and sufficient ones.
The paper's central contribution, however, is the organization that connects
these characterizations with established laws across all four division
conventions.

Earlier studies bring division definitions into common frameworks
\cite{boute1992,leijen2001_divmod,bantchev2006_divmod}, and formal libraries
establish many individual laws~\cite{coq8132_intdiv}. What they do not provide
is this systematic development of integer-division algebra from the
properties of unrounded rational division. The comparisons below explain how
established results fit into that development and where it extends them.
They also relate the resulting algebra to automated verification, synthesis,
and generalization of compiler rewrites.

The comparisons follow the subsection structure and notation of Section~2;
theorem numbers refer to that section. All divisors are nonzero.
E, T, F, and C denote Euclidean, truncating, floor, and ceiling division.

\input{appendices/related-work-mathematics}

%% file: appendices/related-work-mathematics.tex
\subsection{Rounding Semantics, Exactness, and Congruence}
\label{audit:mathematics}

At the level of the four rounding semantics, a unifying viewpoint is
already established. Meertens and the Spice Lisp interface make quotient--remainder
reconstruction explicit
\cite{meertens1976_integral_division,steele_fahlman1981_spice_lisp}.
Boute relates quotient-first and remainder-first definitions
\cite{boute1992}; Leijen expresses the quotient through a rounding function
\cite{leijen2001_divmod}; and Bantchev develops a framework based on integer
approximation~\cite{bantchev2006_divmod}. These works supply the common
semantic foundation used in Section~2.1. They unify ways of defining
division, but do not develop the five topics of Section~2
as a common four-profile treatment of rational division laws.

On the zero-quotient question, Coq already gives E/T/F characterizations
of both a zero quotient and a remainder equal to the dividend
\cite{coq8132_intdiv}. Those results cover the corresponding cases of
Theorem~2.1. The comparison in that development stops at E/T/F; the
catalogue includes the ceiling case obtained by floor duality,
$a\cdiv d=-((-a)\fdiv d)$, and compares all four conditions in one statement.

The divisibility and congruence notions in Definition~2.2 are standard
ones shared with the integer libraries
\cite{coq8132_intdiv,mathcomp115_intdiv}. The following exactness criterion
also has direct precedents: Bantchev equates a zero remainder with an
integral unrounded quotient~\cite[p.~227]{bantchev2006_divmod}, and Coq and
HOL4 formalize corresponding divisibility equivalences
\cite{coq8132_intdiv,hol4_integer}. Theorem~2.3 inherits that criterion.
Here the underlying notions and result are established; their role in
the catalogue is to provide the common reference point for the
profile-dependent laws that follow.

The relationship between congruence and remainder equality exposes a
specific gap in the prior comparison. Boute establishes E/F periodicity and points out its failure
for truncation~\cite[Sec.~3.1, pp.~134--135]{boute1992}; MathComp formalizes
the Euclidean equivalence between congruence and remainder equality
\cite{mathcomp115_intdiv}. These results do not give a complete comparison
of two truncating representatives. Theorem~2.4 supplies that classification,
covering both equality and the difference between representatives when
equality fails.\footnote{The earlier public nvFuser integer-division note
records a version of this same research, including the truncating
representative classification and laws used in the released simplifier
\cite{nvfuser_integer_division_note2024}. The present paper develops that
research into a unified four-profile catalogue with formal proofs and a
compiler evaluation.}
It turns the failure of periodicity into conditions that can be used
throughout the later truncating laws. The C cases are related to the
established floor algebra through floor--ceiling duality.

The choice of arithmetic semantics also connects this topic to compiler
verification. Alive verifies LLVM rewrite patterns, including ones
parameterized by constants and types, while Alive2 checks transformations
between LLVM functions~\cite{lopes2015_alive,lopes2021_alive2}. These
systems establish correctness under the chosen IR semantics. They do
not present the cross-convention organization of algebraic laws developed
here.

\subsection{Distributivity over Addition}

Existing quotient-addition results explain parts of the problem at
different levels. Isabelle's floor carry formula records the
correction to the sum of the quotients~\cite{isabelle2013_divides}.
HOL4's quotient-uniqueness result gives a general characterization of a
valid truncating quotient--remainder decomposition~\cite{hol4_integer}.
The former is a floor identity, and the latter is a foundation for deriving
addition laws; neither states the complete truncating no-carry criterion.
Theorem~2.5 makes the additivity question explicit across the four profiles
and gives its exact conditions, including the truncating sign condition.

When one addend is exactly divisible, Coq already gives the E/F quotient
and remainder laws. With $d\mid a$, its truncating versions assume
$(a+b)b\geq0$~\cite{coq8132_intdiv}. This guard is sufficient but leaves out
valid cases with an exactly divisible residual addend. Theorem~2.6
includes that alternative and proves the necessary and sufficient
condition $(a+b)b\geq0\ \lor\ d\mid b$. The C version follows from the
established floor law by duality.

The shared-factor window has a stronger affine predecessor in the
Euclidean setting. Compiler strength reduction studies
positive affine indices~\cite[Secs.~3--4]{amarasinghe1999}, while Euclidean
affine functions support calendar calculations~\cite{neri_schneider2023}.
The Coq development accompanying the Halide study states, for $d\ne0$,
$h>0$, and $h\mid d$~\cite{newcomb2020_halide_coq},
\[
 (xh+b)\ediv d=
 \bigl(x+(b\ediv h)\bigr)\ediv(d\ediv h).
\]
The Euclidean window in Theorem~2.7 is its specialization to
$0\leq b<h$, with the remainder law following by reconstruction.
This precedent therefore covers more than the Euclidean quotient window.
Its statement does not supply the corresponding T/F/C windows or a
comparison among them. Theorem~2.7 supplies those sufficient windows.

For remainder reduction of a sum, Coq gives unconditional E/F laws and
a truncating law under the sufficient condition $ab\geq0$
\cite{coq8132_intdiv}. It does not characterize all valid truncating
instances. Theorem~2.8 supplies an exact condition using the representative
classification of Theorem~2.4; the C law follows by floor duality.
This connects the gap in the remainder-sum guard with the exactly
divisible-addend case above: both require a complete account of when
congruent truncating inputs select the same remainder.

The distinction between exact conditions and convenient guards is also
studied in automatic precondition inference. Alive-Infer produces weakest
preconditions as well as succinct partial ones, and can generalize concrete
optimizations from Souper, a synthesizer of LLVM expression replacements
\cite{menendez2017_alive_infer,sasnauskas2017_souper}. Hydra generalizes
optimizations and their preconditions into reusable guarded
rules~\cite{hydra2024_generalization}. These studies address how to obtain
and generalize guarded rewrites. They do not give the four-convention
account of the addition-law family above, including the relationships
between exact conditions, sufficient guards, and affine specializations.

\subsection{Multiplicative Laws}

The operand-negation formulas in Boute's account
\cite[pp.~131, 133]{boute1992} and Coq's E/T/F formalization
\cite{coq8132_intdiv} already supply the basic signed identities.
Theorem~2.9 brings these results together with their ceiling duals.
The same signed conversions are used in the nested-division laws below.

Exact quotient scaling has a Euclidean formulation in MathComp and
T/F counterparts in HOL4~\cite{mathcomp115_intdiv,hol4_integer}.
Theorem~2.10 gives a common, profile-independent formulation of these
established laws.

Coq already gives the full truncating product-remainder law without an
additional same-sign guard,
as well as the E/F laws~\cite{coq8132_intdiv}. Theorem~2.11 inherits those
cases and includes the C counterpart.

Common-factor remainder cancellation has a different relationship to
prior work: an equivalence of formulations. Coq states a scaling law for operands
written as products, with a nonzero factor for T/F and a positive one
for E~\cite{coq8132_intdiv}. Theorem~2.12 starts from a common divisor
and expresses the reduced operands as exact quotients. Writing the
operands as $gA$ and $gB$ identifies the two statements; the E form uses
the positive factor $|g|$, and C follows from F. The common-factor formulation places it in
the cancellation framework also used for division by an exact quotient
below.

\subsection{Reassociation of Nested Divisions}

Successive division appears in \emph{Concrete Mathematics} as nested floor
and ceiling identities~\cite{concrete_math_1994}, and Isabelle gives paired
floor quotient and remainder identities with a positive second divisor
\cite{isabelle2013_divides}. Coq's truncating pair already allows
arbitrary nonzero signed divisors. Its cited Euclidean and floor pairs,
however, require a positive first and second divisor, respectively
\cite{coq8132_intdiv}. Those statements stop at different positive-divisor
cases. Combining them with the operand-negation laws gives the common
signed formulation of Theorem~2.13, including the C forms obtained by
floor duality.

Division by an exact quotient has an
explicit Euclidean precedent in Halide's rewrite algebra. Newcomb et al. combine solver checking,
Coq proofs, and synthesis of rules and predicates
\cite{newcomb2020_halide}. Their published rules include, for $c_0>0$,
$c_0\mid c_1$, and $c_1\ediv c_0\ne0$,
$(xc_0)\ediv c_1=x\ediv(c_1\ediv c_0)$
\cite[p.~166:21]{newcomb2020_halide}; the accompanying Coq development
also proves it~\cite{newcomb2020_halide_coq}. Reversing this equality gives
the positive-factor E case of Theorem~2.14. This precedent already permits
the outer quotient to round, requiring exactness only of the inner one.

Coq's T/F common-factor quotient cancellation gives the corresponding
cases~\cite{coq8132_intdiv}. Writing the exactly divisible denominator as
$b=cB$ exposes the common factor in $(ca)\idiv{\rho}(cB)$.
The compiler rewrite and the library cancellation law are thereby
two forms of the same identity. Halide's Euclidean statement alone does
not provide the full four-profile comparison; the E sign normalization
and the C duality complete its connection with the signed cancellation
laws.

\subsection{Order and Cross-Multiplication}

To eliminate a quotient from an inequality, MathComp explicitly gives
the positive-divisor Euclidean equivalence
$i\ediv d<D\ \Longleftrightarrow\ i<Dd$ under $d>0$
\cite{mathcomp115_intdiv}. Neri and Schneider study the more general
intervals of inputs that produce a given quotient of a positive Euclidean
affine function~\cite{neri_schneider2023}. The comparison rewrite selects
a boundary of those intervals, connecting a library inequality to affine
arithmetic.

These results address the positive-divisor Euclidean setting; they do
not provide the four-profile signed threshold table of Theorem~2.15.
That table relates the established Euclidean comparison to integer floor
and ceiling thresholds and the operand-sign laws.

%% file: appendices/artifact.tex
\section{Artifact Appendix}
\label{app:artifact}
\label{ae:first-page}

\subsection{Availability and contents}

Version~0.1.0 of the artifact is publicly archived at
\url{https://doi.org/10.5281/zenodo.24121917}. The archive contains two
components: a Lean proof package for the algebra in Sections~2--3, and the
30 independent compiler changes reported in Section~4 and
Table~\ref{tab:compiler-outcomes}.

The \texttt{lean/} directory contains the formal statements and proofs for
Euclidean, truncating, floor, and ceiling division, together with their
toolchain and dependency pins. This archived Lean package is a fixed
snapshot for reproducing this paper. We maintain the public repository at
\url{https://github.com/zasdfgbnm/int-div}, where we will publish
compatibility updates for newer Lean toolchains and mathlib releases.

The \texttt{compiler-changes/} directory contains one patch and one
explanatory README per change, with standalone
reproducers where applicable. All eight correctness repairs have standalone
reproducers. The collection index identifies each change's upstream revision
and corresponding paper results. The nvFuser trace census in Section~5 is
outside the scope of this archive.

\subsection{Requirements}

A Linux x86-64 CPU workstation with Internet access is recommended for the
compiler changes. No GPU or proprietary software is required. The Lean
package pins Lean~4.35.0 and its dependencies; installation instructions are
available in the \href{https://lean-lang.org/install/}{Lean installation
guide}.

Build each compiler at the revision recorded in the archive, following its
official build guide:
\href{https://llvm.org/docs/GettingStarted.html}{LLVM},
\href{https://mlir.llvm.org/getting_started/}{MLIR},
\href{https://gcc.gnu.org/install/}{GCC},
\href{https://github.com/openjdk/jdk/blob/87952df444ec7bc0db3f25bbeebd10204180e609/doc/building.md}{OpenJDK},
\href{https://github.com/WebAssembly/binaryen\#readme}{Binaryen}, and
\href{https://tvm.apache.org/docs/install/from_source.html}{TVM}.
The change READMEs and reproducer instructions describe the relevant tests
and any additional dependencies. Memory, disk space, and build time depend
on the selected compiler and build configuration; the projects can be
evaluated separately.

\subsection{Installation and proof checking}

Download the ZIP from Zenodo, extract it, and verify the file manifest:
\begin{lstlisting}
unzip integer-division-artifact-0.1.0.zip
cd integer-division-artifact-0.1.0
shasum -a 256 -c MANIFEST.sha256
\end{lstlisting}
Every manifest entry should report \texttt{OK}. After installing Lean's
toolchain manager, \texttt{elan}, check the proof package with Lake, Lean's
build tool:
\begin{lstlisting}
cd lean
lake build
lake lint
\end{lstlisting}
Both commands should complete successfully. The expected result is checking
the statements and proofs corresponding to Table~1,
Definition~\ref{def:divisibility-congruence}, the numbered theorems, and the
worked examples. The file \texttt{Specification.lean} proves the equivalence
of Table~1's specifications; \texttt{Paper.lean} states the numbered results
in publication order. Another Lean development can use the package through
\texttt{import IntegerDivision}.

\subsection{Compiler changes}

Each change is evaluated against its own unmodified upstream snapshot.
Starting from \path{compiler-changes/README.md}, select a change and follow
its README:
\begin{enumerate}
  \item Obtain the pinned upstream revision, build it using the project's
  instructions, and inspect the reported baseline behavior. Run any supplied
  standalone reproducer with the unpatched compiler.
  \item Apply that change's \texttt{patch.diff} from the upstream source root
  using \texttt{git apply}, rebuild the affected components, and run the
  regression tests and any supplied standalone reproducers described for
  that change.
  \item Compare the results with the README's \emph{Before the patch} and
  \emph{After the patch} sections. Restore the pinned upstream state before
  evaluating another change; the patches are independent and are not stacked.
\end{enumerate}

For a correctness repair, the reproducer should expose the documented
failure before the patch and the corrected behavior afterward. For an
optimization, the expected result is the additional rewrite, folded
expression, or analysis fact identified in the README. Together, the records
cover eight correctness repairs and twenty-two optimizations across the six
compiler systems in Table~\ref{tab:compiler-outcomes}. The Lean build checks
the mathematical laws; the compiler tests check their implementations.

Reviewers may additionally run the full upstream test suites for broader
regression coverage; these can take substantially longer. Each change's
README records the tests performed and the scope of the reported validation.
\label{ae:last-page}
